\documentclass[onecolumn,10pt]{IEEEtran}
\usepackage{amsmath,amssymb,amsthm,mathtools,mathrsfs}
\usepackage[T1]{fontenc}
\usepackage{microtype,booktabs,array}
\usepackage{cite}
\usepackage[hidelinks]{hyperref}
\newtheorem{theorem}{Theorem}

\newtheorem{lemma}{Lemma}
\newtheorem{definition}{Definition}
\newcommand{\calX}{\mathcal X}
\newcommand{\calP}{\mathcal P}
\newcommand{\calB}{\mathcal B}
\newcommand{\calF}{\mathcal F}
\newcommand{\calW}{\mathcal W}

\newcommand{\bbE}{\mathbb E}
\newcommand{\bQ}{\mathbf Q}
\newcommand{\bP}{\mathbf P}

\allowdisplaybreaks[2]

\providecommand{\bbR}{\mathbb R}
\providecommand{\calR}{\mathcal R}
\providecommand{\calT}{\mathcal T}
\providecommand{\calA}{\mathcal A}
\providecommand{\calG}{\mathcal G}

\providecommand{\calL}{\mathcal L}
\providecommand{\calK}{\mathcal K}

\providecommand{\calS}{\mathcal S}
\providecommand{\calE}{\mathcal E}

\newcommand{\MD}{\mathrm{MD}}
\newcommand{\rmQ}{\mathrm{Q}}

\usepackage{tikz,pgfplots}
\usetikzlibrary{arrows.meta,positioning}
\pgfplotsset{compat=1.18}

\providecommand{\bbN}{\mathbb N}
\providecommand{\bone}{\mathbf 1}
\providecommand{\calC}{\mathcal C}
\providecommand{\calN}{\mathcal N}
\providecommand{\bSigma}{\boldsymbol\Sigma}
\providecommand{\bGamma}{\boldsymbol\Gamma}
\providecommand{\hatX}{\widehat X}
\providecommand{\lrangle}[2]{\langle #1,#2\rangle}
\DeclareMathOperator{\var}{Var}
\DeclareMathOperator{\cov}{Cov}

\newcommand{\calH}{\mathcal H}
\newcommand{\calD}{\mathcal D}
\newcommand{\hatS}{\widehat S}
\newcommand{\barX}{\bar X}
\newcommand{\barJ}{\bar J}
\newcommand{\hatbarX}{\widehat{\barX}}
\newcommand{\tildeX}{\widetilde X}
\newcommand{\tildeB}{\widetilde{\calB}}
\newcommand{\bzero}{\mathbf 0}

\newcommand{\bI}{\mathbf I}
\newcommand{\bT}{\mathbf T}
\newcommand{\bV}{\mathbf V}
\newcommand{\bH}{\mathbf H}
\newcommand{\bG}{\mathbf G}
\newcommand{\bt}{\mathbf t}
\newcommand{\bu}{\mathbf u}
\newcommand{\by}{\mathbf y}

\usetikzlibrary{calc}
\providecommand{\MD}{\mathrm{MD}}
\allowdisplaybreaks[2]

\begin{document}

\title{Second-Order Asymptotics for \\Gaussian Multiple Descriptions}

\author{Lin Zhou\thanks{L. Zhou is with the School of Automation and Intelligent Manufacturing, Southern University of Science and Technology, Shenzhen, China (e-mail: zhoul9@sustech.edu.cn).}}

\maketitle
\begin{abstract}
We revisit the multiterminal lossy source coding problem named multiple descriptions for Gaussian memoryless sources under the quadratic distortion measure and derive the exact second-order asymptotics subject to a constraint on the joint excess-distortion probability. In this problem, an encoder compresses a source sequence into two messages and three decoders aim to recover the source sequence within different distortion levels. Each of the two side decoders has access to one of the two messages while the central decoder has access to both messages and aims to achieve a strictly smaller distortion level than the two side decoders. The first-order asymptotics of Gaussian multiple descriptions was characterized by Ozarow (Bell Syst. Tech. J., 1980). For any boundary rate pair of the first-order asymptotics, we characterize the second-order coding region concerning the order and the exact coefficients of the second dominant terms of the coding rates for a non-vanishing joint excess-distortion probability when the blocklength increases. In particular, we show that the second-order coding region varies as a function of the distortion levels of three decoders. Specifically, each active individual rate constraint has dispersion $1/2$, as in point-to-point Gaussian lossy source coding. The sum rate dispersion varies from $1/2$ to $2$ depending on the three distortion levels. To prove our results, for achievability, we use the second-moment method and independent repetitions of pairs of Gaussian codebooks to construct a single code that covers a ball of source sequences. For the converse, we apply the entropy power inequality to a source uniformly distributed over the set of successfully reconstructed source sequences and use the volume of the set to bound its Gaussian probability.
\end{abstract}


\section{Introduction}\label{sec:intro}
Shannon~\cite{shannon1959fidelity} characterized the minimum asymptotically achievable rate for lossy source coding under an expected distortion constraint. This minimum rate is known as the rate-distortion function. The same asymptotic result also holds if one uses the criterion of a vanishing excess-distortion probability~\cite[Eq.~(3.8)]{zhoumotani2023monograph}. For low-latency compression, a natural question is how closely the rate-distortion function approximates the minimum coding rate at a given blocklength. This question was addressed independently by Ingber and Kochman~\cite{ingberkochman2011} and Kostina and Verd\'u~\cite{kostinaverdu2012}, who derived second-order asymptotics for both discrete memoryless sources under bounded distortion measures and Gaussian memoryless sources under the quadratic distortion measure. The result is named second-order asymptotics since it characterizes the first two dominant terms of the minimal coding rate as the blocklength increases. In particular, Kostina and Verd\'u~\cite{kostinaverdu2012} also derived finite blocklength achievability and converse bounds. By comparing the second-order asymptotics with these finite blocklength bounds, Kostina and Verd\'u showed that second-order asymptotics provides a tight approximation to the performance of optimal codes at moderate blocklengths of roughly $1000$~\cite[Fig.~8]{kostinaverdu2012}.


The above point-to-point result has been generalized to multiterminal settings, where multiple encoders, multiple decoders or even multiple source sequences appear. A classical problem is successive refinement~\cite{equitzcover1991}, where a source sequence is compressed into two messages and two decoders aim to recover the source sequence with different distortion levels depending on their access to messages. Specifically, the first decoder reconstructs the sequence using the first message alone, while the second decoder uses both messages to attain a strictly smaller distortion level. The first-order asymptotics of successive refinement was derived by  Rimoldi~\cite{rimoldi1994sr} while the second-order asymptotics was characterized by Zhou, Tan and Motani~\cite[Sec.~VI]{zhoutanmotani2017sr} under the joint excess-distortion probability criterion and by No, Ingber and Weissman~\cite{noingberweissman2016sr} under separate constraints on the excess-distortion probabilities. Another classical problem is the compression of correlated source sequences for separate reconstruction at two receivers. Gray and Wyner~\cite{graywyner1974} introduced this problem. In the Gray--Wyner problem, two correlated source sequences are compressed into a common message and two private messages. Each decoder uses the common message and its own private message to reconstruct the corresponding source sequence within a prescribed distortion level. The first-order asymptotics for this problem was obtained by Gray and Wyner~\cite{graywyner1974} for both lossless and lossy cases while the second-order asymptotics was characterized by Watanabe~\cite{watanabe2017gw} for the lossless case, by Zhou, Tan and Motani~\cite{zhoutanmotani2017gw} for discrete memoryless sources under bounded distortion measures and by Zhou and Yu~\cite[Theorem~1]{zhouyu2026gw} for Gaussian memoryless sources under the quadratic distortion measure.

For many multiterminal lossy source coding problems, even the first-order rate region remains unknown. One such problem is multiple descriptions~\cite{elgamalcover1982,goyal2001}. In this problem, an encoder compresses a source sequence into two messages. Each side decoder has access to one message, while the central decoder uses both messages to achieve a strictly smaller distortion level than either side decoder. For discrete memoryless sources under bounded distortion measures, the first-order rate region remains open in general despite the available inner and outer bounds~\cite{elgamalcover1982,zhangberger1987,kochmanordentlichpolyanskiy2018}. In contrast, for the Gaussian memoryless source under the quadratic distortion measure, the first-order asymptotics was characterized by Ozarow~\cite[Theorem~1]{ozarow1980}, while the second-order rate region has remained open. The key challenges lie in how to choose a pair of codewords that meets all three distortion constraints simultaneously and how to derive a matching converse result that accounts for the dependence between the two messages when the joint excess-distortion probability does not vanish. In this paper, using Gaussian random coding and entropy power techniques, we address these challenges and obtain the exact second-order asymptotics for Gaussian multiple descriptions. In particular, for achievability, we independently generate several pairs of Gaussian codebooks and allow the encoder to select a different pair for each source sequence. We show that a polynomial number of repetitions suffices to cover an entire ball of source sequences without affecting the second-order coding rates.

\subsection{Main Contributions}\label{sec:contributions}

We first classify the rate pairs on the boundary of the first-order asymptotics into five cases. Note that there are two lower bounds on the sum rate for Gaussian multiple descriptions. Since the central decoder has access to both messages, the sum rate is at least the rate-distortion function at the central distortion level. Since each side decoder has access to only one message, the sum rate is at least the sum of the two rate-distortion functions at the side distortion levels. Now, depending on the three distortion levels, Ozarow's first-order asymptotics~\cite{ozarow1980} leads to three regimes (Lemma~\ref{lem:ozarow-regimes}) for boundary rate pairs. In the central rate dominated regime, the sum rate equals the first lower bound. In the strictly coupled regime, the sum rate strictly exceeds both lower bounds. In the individual rate dominated regime, the sum rate equals the second lower bound. Using the above three regimes on the sum rate, the first-order boundary rate pairs can be classified into at most five cases (cf. Fig. \ref{fig:md-boundary}).

Our main contribution is the exact characterization of second-order asymptotics for each boundary rate pair. Only the first-order rate constraints satisfied with equality affect the second-order coding region. When an individual rate constraint is active, the corresponding dispersion is $1/2$, as in point-to-point Gaussian lossy source coding. Furthermore, we show that the second-order sum rate depends on the three regimes mentioned above: the sum rate dispersion is $1/2$ in the first regime, lies strictly between $1/2$ and $2$ in the second regime and equals $2$ in the third regime. As a sanity check, we show that the second-order asymptotics for point-to-point Gaussian lossy source coding~\cite{ingberkochman2011,kostinaverdu2012} and Gaussian successive refinement~\cite[Sec.~VI]{zhoutanmotani2017sr} can be recovered as special cases of our second-order asymptotics. At a corner point where an individual rate constraint and the sum rate constraint are both active, one might expect to divide the tolerable joint excess-distortion probability between the two constraints. However, the two rate functions fluctuate with the same empirical power. Hence, each active constraint involves the same Gaussian quantile, and we need not split the allowable joint excess-distortion probability.

A key step in our achievability proof is to construct a single code that satisfies all three distortion constraints for every source sequence in a ball. Each side decoder has access to only one message. Even if the two side codewords separately satisfy their respective distortion constraints, their mutual inner product might make the central decoder fail to achieve its distortion constraint. To our best knowledge, we are the first to use independent repetitions of pairs of codebooks to cover an entire source ball under all three distortion constraints. The encoder selects a repetition for each source sequence and includes the same repetition index in both messages. A polynomial number of repetitions suffices, so specifying the index costs only $O(\log n)$ nats per message. For the converse, consider any code with positive probability of successful reconstruction. We introduce a source uniformly distributed over the set of sequences for which all three decoders meet their distortion constraints. Under the uniform distribution, the three expected distortion constraints hold and the differential entropy equals the logarithm of the volume of the set. We apply the entropy power inequality to upper bound the volume and then compare the Gaussian probability of the set with that of a ball of the same volume. For fixed second-order rates at any fixed boundary rate pair, the resulting lower bound on the optimal joint excess-distortion probability differs from our upper bound by at most $O(\log n/\sqrt n)$, which allows us to obtain tight second-order asymptotics.

\subsection{Other Related Studies}

El Gamal and Cover~\cite{elgamalcover1982} derived an inner bound on the first-order rate region for multiple descriptions. The inner bound was shown to be optimal by Ozarow~\cite{ozarow1980} for Gaussian memoryless sources under the quadratic distortion measure and by Ahlswede~\cite{ahlswede1985md} when the sum rate equals the rate-distortion function evaluated at the central distortion level and by Fu and Yeung~\cite[Theorem~1]{fuyeung2002md} for a special case of multiple descriptions where one side decoder reproduces a deterministic function of the source losslessly. However, the inner bound of El Gamal and Cover~\cite{elgamalcover1982} is not tight in general. For a uniform binary source under the Hamming distortion measure, Zhang and Berger~\cite{zhangberger1987} showed that conveying a common codeword in both messages can strictly enlarge the inner bound in~\cite{elgamalcover1982}. Recently, Brolin, Chen and Liu~\cite{brolinchenliu2026md} exhibited a six-symbol source with lossless central reconstruction for which the inner bound of Zhang and Berger is tight but that of El Gamal and Cover is strictly suboptimal. For non-Gaussian sources under the quadratic distortion measure, Zamir~\cite{zamir1999} extended Ozarow's converse and showed that the resulting outer bound is asymptotically tight as both side distortion levels vanish. For memoryless sources under additive distortion measures, Kochman, Ordentlich and Polyanskiy~\cite{kochmanordentlichpolyanskiy2018} derived a lower bound on the sum rate using an auxiliary channel and recovered Ozarow's converse by choosing an additive Gaussian noise channel. Furthermore, Yassaee, Aref and Gohari~\cite[Theorem~8]{yassaeearefgohari2013oneshot} derived a one-shot version of the inner bound of Zhang and Berger by lower bounding the probability that all three distortion constraints are satisfied. Liu, Yassaee and Verd\'u~\cite{liuyassaeeVerdu2019covering} derived mutual covering bounds on the probability that no pair of codewords from two independently generated codebooks belongs to a prescribed set.

We next recall other studies on second-order asymptotics for lossy source coding. Zhou and Motani~\cite{zhoumotani2019fy} bounded the second-order asymptotics for the Fu--Yeung problem~\cite[Theorem~1]{fuyeung2002md}. For point-to-point lossy source coding of memoryless sources under the quadratic distortion measure, Zhou, Tan and Motani~\cite{zhoutanmotani2019gaussiancodebooks} showed that spherical and i.i.d.\ Gaussian codebooks yield the same second-order coding rate under minimum Euclidean distance encoding. Bai, Wu and Zhou~\cite{baiwuzhou2023gaussiansr} derived achievable second-order rates for successive refinement using Gaussian codebooks under both joint and separate excess-distortion probability criteria. Recently, for the discrete Wyner--Ziv problem, where only the decoder has access to side information, Zhou~\cite{zhou2026discretewz} characterized the second-order coding rate. For a summary of second-order asymptotics for lossy source coding, one could refer to the monograph~\cite{zhoumotani2023monograph}.

\subsection{Notation}

Let $\bbN$, $\bbR$, $\bbR_+$ and $\bbR_{+,0}$ denote the sets of positive integers, real numbers, positive real numbers and nonnegative real numbers, respectively. {Given integers} $a\le b$, define $[a:b]:=\{a,a+1,\ldots,b\}$ and, for $a\in\bbN$, define $[a]:=[1:a]$. We use upper-case letters such as $X$ for random variables and lower-case letters such as $x$ for their realizations. Given $n\in\bbN$, write $X^n=(X_1,\ldots,X_n)$ and $x^n=(x_1,\ldots,x_n)$. {Given an event} $\calE$, let $\bone\{\calE\}$ and $\calE^c$ denote its indicator and complement, respectively. {Given a measurable set} $\calS\subseteq\bbR^n$, let $\operatorname{vol}_n(\calS)$ denote its Lebesgue volume and $\partial\calS$ its boundary. {Given a finite set} $\calT$, let $|\calT|$ denote its cardinality. We use bold lower-case letters for column vectors and bold upper-case letters for matrices. We retain the length superscript for sequences such as $X^n$ and $x^n$ and regard them as column vectors in matrix products. Let $\mathbf{0}_d$ denote the zero vector in $\bbR^d$ for $d\in\bbN$. {Given a real matrix} $\mathbf{A}$, $\mathbf{A}^{\mathsf T}$ and $\sigma_{\max}(\mathbf{A})$ denote its transpose and largest singular value, respectively. If $\mathbf{A}$ is square, we use $\det \mathbf{A}$ to denote its determinant. Given any integer $d\in\bbN$, let $\mathbf{I}_d$ denote the $d\times d$ identity matrix. For real symmetric matrices $\mathbf{A}$ and $\mathbf{B}$ of the same size, we use $\mathbf{A}\succeq \mathbf{B}$ to mean that $\mathbf{A}-\mathbf{B}$ is positive semidefinite. Given any two vectors $(\mathbf{x},\mathbf{y})\in(\bbR^d)^2$, define $\lrangle{\mathbf{x}}{\mathbf{y}}:=\mathbf{x}^{\mathsf T}\mathbf{y}$ and $\|\mathbf{x}\|:=\sqrt{\lrangle{\mathbf{x}}{\mathbf{x}}}$. Given $n\in\bbN$, for any two sequences $(a_n,b_n)$ such that $b_n>0$, as $n\to\infty$, we write $a_n=O(b_n)$ if $|a_n|/b_n$ is bounded, $a_n=o(b_n)$ if $|a_n|/b_n\to 0$ and $a_n\asymp b_n$ if $a_n/b_n$ lies between two fixed positive constants.

Given a set $\calX$, let $\calP(\calX)$ collect all distributions on the set  $\calX$. Given a distribution $P_X\in\calP(\calX)$, let $P_X^n=P_X^{\otimes n}$ denote its $n$-fold product. Let $\calN(\mu,\sigma^2)$ denote the Gaussian distribution with mean $\mu\in\bbR$ and variance $\sigma^2$. Given $d\in\bbN$, let $\calN(\boldsymbol{\mu},\bSigma)$ denote the $d$-dimensional Gaussian distribution with mean vector $\boldsymbol{\mu}\in\bbR^d$ and covariance matrix $\bSigma\in\bbR^{d\times d}$. Let {$\Phi(\cdot)$} denote the standard Gaussian cumulative distribution function (cdf), {$\rmQ(\cdot):=1-\Phi(\cdot)$} its complementary cdf and {$\rmQ^{-1}(\cdot)$} the inverse of {$\rmQ(\cdot)$} on $(0,1)$. Given $d\in\bbN$, let $\chi_d^2$ and $\Gamma(\cdot)$ denote the chi-square distribution with $d$ degrees of freedom and the gamma function, respectively. We use $\bbE[\cdot]$, $\var(\cdot)$ and $\cov(\cdot,\cdot)$ for expectation, variance and covariance, respectively. {Given a random vector} $U^d\in\bbR^d$, we use $\cov(U^d)$ to denote its covariance matrix. We denote discrete entropy, differential entropy, mutual information and relative entropy by {$H(\cdot)$}, {$h(\cdot)$}, $I(\cdot\,;\cdot)$ and $D(\cdot\|\cdot)$, respectively. {Given an absolutely continuous random vector} $T^n$ with finite differential entropy, define its entropy power as $N(T^n):=(2\pi e)^{-1}\exp(2h(T^n)/n)$. All logarithms are natural and rates are measured in nats per source symbol.

\section{Problem Formulation and First-Order Region}\label{sec:model}

\subsection{System Model and Definitions}
\begin{figure}[tb]
\centering
\begin{tikzpicture}[>=stealth,font=\normalsize,line width=.85pt]
\tikzset{mddecoder/.style={draw,minimum width=17mm,minimum height=10mm,inner sep=0pt}}
\node[draw,minimum width=18mm,minimum height=29mm,inner sep=0pt] (f) at (0,0) {$f$};
\node[anchor=east] (x) at (-1.70,0) {$X^n$};
\draw[->] (x.east) -- (f.west);
\node[mddecoder] (p1) at (4.60,1.25) {$\phi_1$};
\node[mddecoder] (p0) at (4.60,0) {$\phi_0$};
\node[mddecoder] (p2) at (4.60,-1.25) {$\phi_2$};
\draw[->] (.92,1.25) -- node[pos=.28,above] {$J_1$} (p1.west);
\draw[->] (.92,-1.25) -- node[pos=.28,below] {$J_2$} (p2.west);
\fill (2.65,1.25) circle (1.4pt);
\fill (2.65,-1.25) circle (1.4pt);
\draw[->] (2.65,1.25) -- (2.65,.22) -- (3.73,.22);
\draw[->] (2.65,-1.25) -- (2.65,-.22) -- (3.73,-.22);
\foreach \decoder/\index in {p1/1,p0/0,p2/2}{
\draw[->] (\decoder.east) -- ++(1.10,0) node[right] {$(\hatX_{\index}^n,D_{\index})$};}
\end{tikzpicture}
\caption{System model for multiple descriptions}
\label{fig:md-system}
\end{figure}
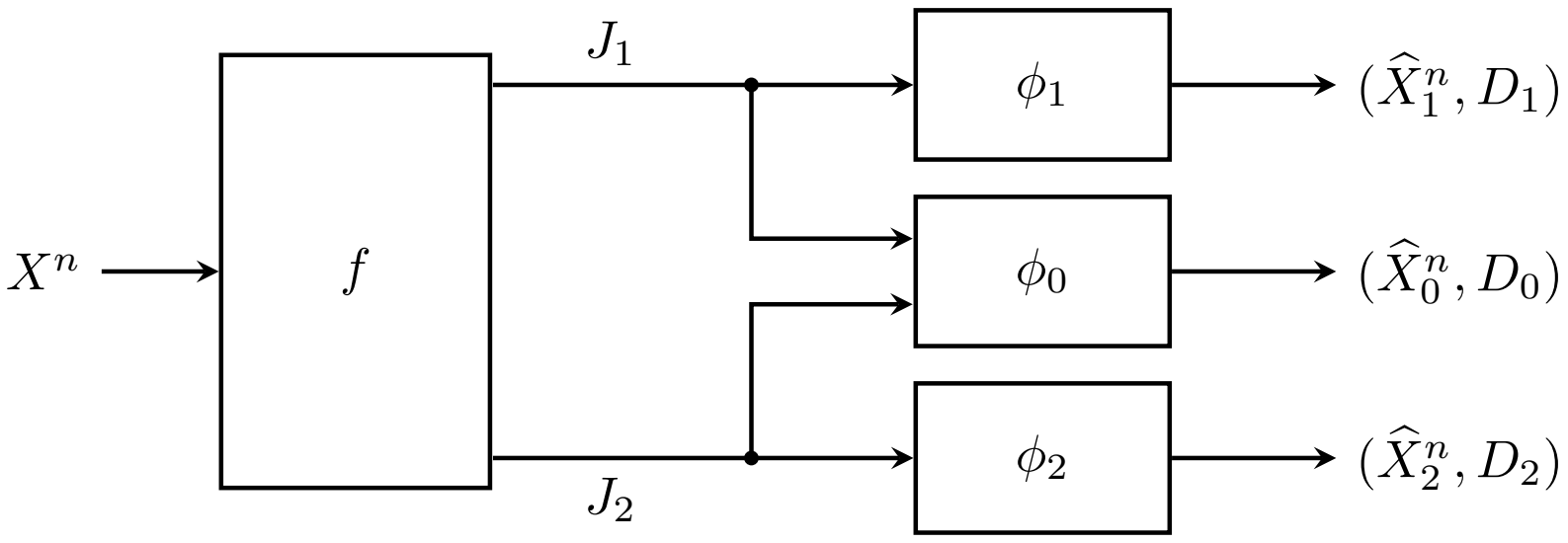

Let $S\in\bbR_+$ denote the source variance and let $(D_0,D_1,D_2)\in\bbR_+^3$ be fixed distortion levels such that
\begin{align}\label{eq:distortion-assumptions}
0<D_0<\min\{D_1,D_2\}\le\max\{D_1,D_2\}<S.
\end{align}
Let $X^n=(X_1,\ldots,X_n)$ be a sequence generated i.i.d. from $P_X=\calN(0,S)$. As illustrated in Fig.~\ref{fig:md-system}, in multiple descriptions, there is one source sequence $X^n$, one encoder {$f(\cdot)$} and three decoders {$\phi_0(\cdot,\cdot)$, $\phi_1(\cdot)$ and $\phi_2(\cdot)$}. The encoder {$f(\cdot)$} compresses $X^n$ into two messages $(J_1,J_2)$. For each $i\in[2]$, the side decoder {$\phi_i(\cdot)$} uses only the $i$-th message $J_i$ to reconstruct $X^n$ as $\hatX_i^n$ within distortion level $D_i$. The central decoder {$\phi_0(\cdot,\cdot)$} uses both {messages} $(J_1,J_2)$ to reconstruct $X^n$ as $\hatX_0^n$ within distortion level $D_0$. For each $i\in[2]$, let $M_i\in\bbN$ denote the number of possible messages for the $i$-th message $J_i$. The corresponding message length and coding rate are $\log M_i$ nats and $\frac{1}{n}\log M_i$ per source symbol, respectively.

Fix three integers $(n,M_1,M_2)\in\bbN^3$. A code for multiple descriptions is defined formally as follows.
\begin{definition}\label{def:md-code}
An $(n,M_1,M_2)$-code $\mathsf C$ consists of an encoder {$f(\cdot)$}, two side decoders {$\phi_1(\cdot)$ and $\phi_2(\cdot)$} and a central decoder {$\phi_0(\cdot,\cdot)$} such that
\begin{align}\label{eq:encoder}
\begin{aligned}
f&:\bbR^n\longrightarrow[M_1]\times[M_2],\\
\phi_i&:[M_i]\longrightarrow\bbR^n,~i\in[2],\\
\phi_0&:[M_1]\times[M_2]\longrightarrow\bbR^n.
\end{aligned}
\end{align}
\end{definition}
Given a source sequence $x^n\in\bbR^n$, let $(j_1,j_2)=f(x^n)$ denote the two messages. The corresponding reconstructions are $\hat x_i^n=\phi_i(j_i)$ for $i\in[2]$ and $\hat x_0^n=\phi_0(j_1,j_2)$. Similarly, {given the random sequence} $X^n$, we denote $(J_1,J_2)=f(X^n)$, $\hatX_i^n=\phi_i(J_i)$ for $i\in[2]$, and $\hatX_0^n=\phi_0(J_1,J_2)$.

To evaluate the performance of a code, we consider the joint excess-distortion probability under quadratic distortion. Given $(x^n,\hat x^n)\in(\bbR^n)^2$, define the quadratic distortion as follows:
\begin{align}\label{eq:distortions}
d(x^n,\hat x^n):=\frac{1}{n}\sum_{k\in[n]}(x_k-\hat x_k)^2.
\end{align}
{Given a code} $\mathsf C$, define the joint excess-distortion set as
\begin{align}\label{eq:joint-error-set}
\calE_n(\mathsf C):=\bigl\{x^n\in\bbR^n:\exists\,j\in[0:2],\ d(x^n,\hat x_j^n)>D_j\bigr\}
\end{align}
and the joint excess-distortion probability of $\mathsf C$ is
\begin{align}\label{eq:joint-error}
\mathrm{P}_{\mathrm{e},n}(\mathsf C):=P_X^n\bigl(\calE_n(\mathsf C)\bigr).
\end{align}

\begin{definition}\label{def:optimal-probabilities}
Let $\calC_n(M_1,M_2)$ denote the set of all  $(n,M_1,M_2)$-codes. Define the optimal joint non-excess-distortion probability as
\begin{align}\label{eq:optimal-nonexcess}
\mathrm{P}_{\mathrm{c},n}^{*}(M_1,M_2):=\sup_{\mathsf C\in\calC_n(M_1,M_2)}
P_X^n\bigl(\calE_n(\mathsf C)^c\bigr).
\end{align}
Given nonnegative real numbers $(R_1,R_2)\in\bbR_{+,0}^2$, define the optimal joint excess-distortion probability as
\begin{align}\label{eq:optimal-joint-error}
\mathrm{P}_{\mathrm{e},n}^{*}(R_1,R_2):=
\inf_{\mathsf C\in\calC_n(\lfloor e^{nR_1}\rfloor,\lfloor e^{nR_2}\rfloor)}
\mathrm{P}_{\mathrm{e},n}(\mathsf C)
=1-\mathrm{P}_{\mathrm{c},n}^{*}\bigl(\lfloor e^{nR_1}\rfloor,\lfloor e^{nR_2}\rfloor\bigr).
\end{align}
\end{definition}
In particular, for any $(n,M_1,M_2)$-code $\mathsf C$, we have $\mathrm{P}_{\mathrm{e},n}^{*}(n^{-1}\log M_1,n^{-1}\log M_2)\le\mathrm{P}_{\mathrm{e},n}(\mathsf C)$. When considering a sequence of codes, we suppress the dependence of $M_1$, $M_2$ and $\mathsf C$ on $n$ for ease of notation.

\begin{definition}\label{def:first-order}
A rate pair $(R_1,R_2)\in\bbR_{+,0}^2$ is said to be first-order achievable if there exists a sequence of $(n,M_1,M_2)$-codes $\mathsf C$ such that
\begin{align}\label{eq:first-order-achievable}
\limsup_{n\to\infty}\frac{\log M_i}{n}\le R_i,\qquad i\in[2],
\end{align}
and
\begin{align}\label{eq:first-order-error}
\lim_{n\to\infty}\mathrm{P}_{\mathrm{e},n}(\mathsf C)=0.
\end{align}
The rate-distortion region $\calR_{\MD}(S)$ is the convex closure of the set of all first-order achievable rate pairs.
\end{definition}

We next recall the characterization of $\calR_{\MD}(S)$ by Ozarow~\cite{ozarow1980}. Fix a positive real number $w\in\bbR_+$. For each $j\in[0:2]$, define
\begin{align}\label{eq:individual-rates}
r_j(w):=\frac12\log\frac w{D_j}.
\end{align}
In particular, $r_j(S)$ is the rate-distortion function of the Gaussian memoryless source with distortion level $D_j$. Given a nonnegative real number $t\in\bbR_{+,0}$, define
\begin{align}\label{eq:phi}
\phi(w,t):=\frac12\log\frac{w(w+t)(D_0+t)}{D_0(D_1+t)(D_2+t)}.
\end{align}
By continuity, $\phi(w,\infty)=r_0(w)$. Finally, define the sum rate function as
\begin{align}\label{eq:sum rate}
F(w):=\max_{t\in[0,\infty]}\phi(w,t).
\end{align}
Ozarow~\cite[Theorem~1]{ozarow1980} showed that under expected quadratic distortion constraints, the rate-distortion region is characterized by two individual rate constraints and a sum rate constraint. In Appendix~\ref{app:first-order-equivalence}, we show that the same characterization holds under the vanishing joint excess-distortion probability criterion in Definition~\ref{def:first-order}. Specifically, we show that
\begin{align}\label{eq:ozarow-region}
\calR_{\MD}(S)=\left\{(R_1,R_2)\in\bbR_{+,0}^2:R_1\ge r_1(S),\ R_2\ge r_2(S),\ R_1+R_2\ge F(S)\right\}.
\end{align}

\subsection{Definitions of Second-Order Asymptotics}\label{sec:regimes}
In this section, we first determine the boundary rate pairs of the first-order rate region and then define the second-order asymptotics that will be characterized in this paper. 

To determine the first-order boundary rate pairs, we distinguish three regimes for the minimum sum rate and classify the boundary rate pairs into at most five cases. Setting $t=\infty$ and $t=0$ in~\eqref{eq:sum rate}, respectively, we have $F(S)\ge r_0(S)$ and $F(S)\ge r_1(S)+r_2(S)$. The first lower bound is the rate required by the central decoder to achieve its distortion level $D_0$
alone while the second lower bound is the sum of the rates required by the two side decoders to satisfy distortion levels $(D_1,D_2)$ individually. In what follows, we classify the minimum sum rate into three cases by checking which and whether the above two lower bounds are active. To do so, fix any $w>\max\{D_1,D_2\}$. Define two constants
\begin{align}\label{eq:branch-conditions}
\Delta_\infty(w)&:=D_1+D_2-w-D_0,\\
\Delta_0(w)&:=D_0^{-1}+w^{-1}-D_1^{-1}-D_2^{-1}\label{eq:branch-zero}.
\end{align}
Furthermore, define two central distortion levels $d_{\rm c}:=D_1+D_2-S$ and $d_{\rm s}:=(D_1^{-1}+D_2^{-1}-S^{-1})^{-1}$. Note that $d_{\rm s}>d_{\rm c}$. Indeed, it follows from~\eqref{eq:distortion-assumptions} that
\begin{align}\label{eq:threshold-order}
d_{\rm s}-d_{\rm c}=\frac{(D_1+D_2)(S-D_1)(S-D_2)}{S(D_1+D_2)-D_1D_2}>0,
\end{align}
where the denominator equals $SD_1+D_2(S-D_1)>0$. It follows that $\Delta_\infty(S)\ge0$ if and only if $D_0\le d_{\rm c}$, and $\Delta_0(S)\le0$ if and only if $D_0\ge d_{\rm s}$. Thus, $\Delta_\infty(S)<0<\Delta_0(S)$ if and only if $d_{\rm c}<D_0<d_{\rm s}$. In particular, if $D_1+D_2\le S$, then $d_{\rm c}\le0$ and the condition $D_0\le d_{\rm c}$ cannot hold.

The constants in~\eqref{eq:branch-conditions} and~\eqref{eq:branch-zero} describe the behavior of $\partial_t\phi(w,t)$ at the two endpoints of the interval $[0,\infty]$. Specifically, differentiating~\eqref{eq:phi}, we have
\begin{align}\label{eq:phi-shape-derivative}
\partial_t\phi(w,t)=\frac12\left(\frac1{w+t}+\frac1{D_0+t}-\frac1{D_1+t}-\frac1{D_2+t}\right).
\end{align}
When $t=0$, we have $2\partial_t\phi(w,0)=\Delta_0(w)$. When $t\to\infty$, we have $\lim_{t\to\infty}2t^2\partial_t\phi(w,t)=D_1+D_2-w-D_0=\Delta_\infty(w)$. Let $t^*(w)$ denote a maximizer in~\eqref{eq:sum rate}. The following lemma characterizes the optimizer $t^*(S)$ and the corresponding sum rate $F(S)$.

\begin{lemma}\label{lem:ozarow-regimes}
The sum rate $F(S)$ can be classified into the following three regimes.
\begin{enumerate}
\item \emph{Central rate dominated regime.} If $\Delta_\infty(S)\ge0$,  $t\mapsto\phi(S,t)$ is strictly increasing for finite $t\ge0$. Thus, $t^*(S)=\infty$ and
\begin{align}\label{eq:central-face-value}
F(S)=r_0(S)=\frac12\log\frac{S}{D_0}.
\end{align}
\item \emph{Strictly coupled regime.} If $\Delta_\infty(S)<0<\Delta_0(S)$, $\phi(S,\cdot)$ increases strictly to the unique optimizer $t^*(S)\in(0,\infty)$ satisfying $\partial_t\phi(S,t^*(S))=0$ and decreases strictly afterward. Furthermore, we have
\begin{align}\label{eq:coupled-sum rate-value}
F(S)=\frac12\log\frac{S(S+t^*(S))(D_0+t^*(S))}{D_0(D_1+t^*(S))(D_2+t^*(S))}>\max\{r_0(S),r_1(S)+r_2(S)\}.
\end{align}
\item \emph{Individual rate dominated regime.} If $\Delta_0(S)\le0$, then $\phi(S,\cdot)$ is strictly decreasing for $t>0$. Thus, $t^*(S)=0$ and
\begin{align}\label{eq:individual-face-value}
F(S)=r_1(S)+r_2(S)=\frac12\log\frac{S^2}{D_1D_2}.
\end{align}
\end{enumerate}
\end{lemma}
The proof of Lemma~\ref{lem:ozarow-regimes} is provided in Appendix~\ref{app:regimes}.

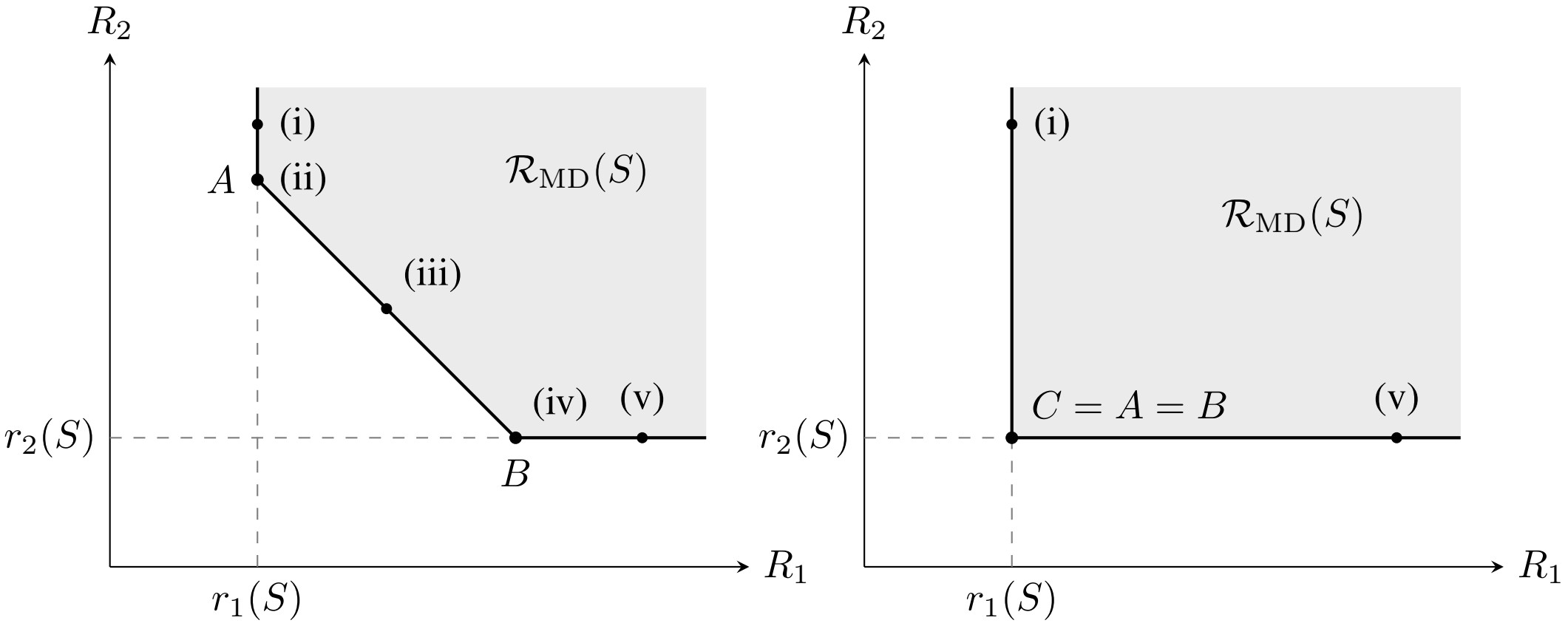
\begin{figure}[tb]
\centering
\begin{tikzpicture}[x=1.10cm,y=1.10cm,>=stealth,font=\normalsize]
\begin{scope}
\fill[gray!16] (1.2,3.15) -- (1.2,3.90) -- (4.85,3.90)
-- (4.85,1.05) -- (3.30,1.05) -- cycle;
\draw[->] (0,0) -- (5.20,0) node[right] {$R_1$};
\draw[->] (0,0) -- (0,4.18) node[above] {$R_2$};
\draw[dashed,gray] (1.2,0) -- (1.2,3.15);
\draw[dashed,gray] (0,1.05) -- (3.30,1.05);
\draw[thick] (1.2,3.90) -- (1.2,3.15);
\draw[thick] (1.2,3.15) -- (3.30,1.05);
\draw[thick] (3.30,1.05) -- (4.85,1.05);
\fill (1.2,3.60) circle (1.4pt) node[right=2pt] {(i)};
\fill (1.2,3.15) circle (1.6pt) node[left=2pt] {$A$} node[right=2pt] {(ii)};
\fill (2.25,2.10) circle (1.4pt) node[above right=1pt] {(iii)};
\fill (3.30,1.05) circle (1.6pt) node[below=2pt] {$B$} node[above right=1pt] {(iv)};
\fill (4.33,1.05) circle (1.4pt) node[above=2pt] {(v)};
\node[below] at (1.2,0) {$r_1(S)$};
\node[left] at (0,1.05) {$r_2(S)$};
\node at (3.80,3.21) {$\calR_{\MD}(S)$};
\node at (2.50,-.92) {(a) $F(S)>r_1(S)+r_2(S)$};
\end{scope}
\begin{scope}[xshift=6.75cm]
\fill[gray!16] (1.2,1.05) rectangle (4.85,3.90);
\draw[->] (0,0) -- (5.20,0) node[right] {$R_1$};
\draw[->] (0,0) -- (0,4.18) node[above] {$R_2$};
\draw[dashed,gray] (1.2,0) -- (1.2,1.05);
\draw[dashed,gray] (0,1.05) -- (1.2,1.05);
\draw[thick] (1.2,3.90) -- (1.2,1.05);
\draw[thick] (1.2,1.05) -- (4.85,1.05);
\fill (1.2,3.60) circle (1.4pt) node[right=2pt] {(i)};
\fill (1.2,1.05) circle (1.6pt) node[above right=2pt] {$C=A=B$};
\fill (4.33,1.05) circle (1.4pt) node[above=2pt] {(v)};
\node[below] at (1.2,0) {$r_1(S)$};
\node[left] at (0,1.05) {$r_2(S)$};
\node at (3.49,2.85) {$\calR_{\MD}(S)$};
\node at (2.50,-.92) {(b) $F(S)=r_1(S)+r_2(S)$};
\end{scope}
\end{tikzpicture}
\caption{Illustration of the  first-order boundary rate for $\calR_{\MD}(S)$.}
\label{fig:md-boundary}
\end{figure}

It follows from Lemma~\ref{lem:ozarow-regimes} that in the first two regimes,
\begin{align}\label{eq:strict-gap}
F(S)>r_1(S)+r_2(S).
\end{align}
Indeed, in the first regime, by the strict monotonicity of $\phi(S,\cdot)$, $F(S)=\phi(S,\infty)>\phi(S,0)=r_1(S)+r_2(S)$. In the second regime,~\eqref{eq:strict-gap} follows from~\eqref{eq:coupled-sum rate-value}. By intersecting the line $R_1+R_2=F(S)$ with $R_1=r_1(S)$ and $R_2=r_2(S)$, respectively, we obtain the two points
\begin{align}\label{eq:boundary-points}
(A,B):=\bigl((r_1(S),F(S)-r_1(S)),(F(S)-r_2(S),r_2(S))\bigr).
\end{align}
Thus, it follows from~\eqref{eq:ozarow-region} that in the first two regimes the boundary of $\calR_{\MD}(S)$ consists of the line segment $AB$, the vertical ray extending upward from $A$ and the horizontal ray extending to the right from $B$. In the third regime, it follows from~\eqref{eq:individual-face-value} that the two points $A$ and $B$ coincide at the corner $C:=A=B=(r_1(S),r_2(S))$. To clarify, in Fig.~\ref{fig:md-boundary}, we plot the first-order boundary rate pairs. We say that a rate constraint is \emph{active} if it is satisfied with equality. As illustrated in Fig.~\ref{fig:md-boundary}(a), only the first individual rate constraint is active on the open vertical ray and only the second is active on the open horizontal ray. The sum rate constraint is active throughout $AB$. Furthermore, the first and the second individual rate constraints are active at $A$ and $B$, respectively. At $C$ in Fig.~\ref{fig:md-boundary}(b), all three constraints are active. In this paper, we characterize the second-order asymptotics for all these cases of boundary rate pairs.

Finally, we define the second-order coding region. Fix a boundary rate pair $(R_1^*,R_2^*)\in\partial\calR_{\MD}(S)$ and $\varepsilon\in(0,1)$.
\begin{definition}\label{def:second-order}
A rate pair $(L_1,L_2)\in\bbR^2$ is said to be second-order $(R_1^*,R_2^*,\varepsilon)$-achievable if there exists a sequence of $(n,M_1,M_2)$-codes $\mathsf C$ satisfying
\begin{align}\label{eq:second-order-definition}
\limsup_{n\to\infty}\frac{\log M_i-nR_i^*}{\sqrt n}&\le L_i,\qquad i\in[2],\\
\limsup_{n\to\infty}\mathrm{P}_{\mathrm{e},n}(\mathsf C)&\le\varepsilon\label{eq:second-order-reliability}.
\end{align}
The second-order coding region $\calL_{\MD}(R_1^*,R_2^*,\varepsilon)$ is the convex closure of the set of all second-order $(R_1^*,R_2^*,\varepsilon)$-achievable rate pairs.
\end{definition}

\section{Main Results and Discussions}\label{sec:main}

\subsection{Preliminaries}\label{sec:preliminaries}
Fix a boundary rate pair $(R_1^*,R_2^*)\in\partial\calR_{\MD}(S)$ and a constant $\varepsilon\in(0,1)$. To characterize the second-order rate region $\calL_{\MD}(R_1^*,R_2^*,\varepsilon)$ in Definition~\ref{def:second-order}, we first identify the active rate constraints for the first-order rate pairs~\eqref{eq:ozarow-region}. Specifically, define the set of active individual rate constraints as
\begin{align}\label{eq:active-constraints}
\calA:=\{i\in[2]:R_i^*=r_i(S)\}
\end{align}
and let $\mathsf a_\Sigma:=\bone\{R_1^*+R_2^*=F(S)\}$ indicate whether the sum rate constraint is active. {Given a real number} $w>\max\{D_1,D_2\}$, let $\calR_{\MD}(w)$ denote the region in~\eqref{eq:ozarow-region} with $S$ replaced by $w$. As we shall show, the second-order rate region depends on the derivatives of the active rate constraints. For each $i\in[2]$, it follows from~\eqref{eq:individual-rates} that $\sqrt2\,S r_i'(S)=1/\sqrt2$. In contrast, the maximizer $t^*(w)$ in~\eqref{eq:sum rate} depends on $w$, which makes the derivative $F'(w)$ not obvious. In the following lemma, we  address this problem by characterizing $F'(w)$ explicitly.
\begin{lemma}\label{lem:rate-derivatives}
The function {$F(\cdot)$} is continuously differentiable on $(\max\{D_1,D_2\},\infty)$ and {$F'(\cdot)$} is locally Lipschitz continuous. In particular, for any $w\in(\max\{D_1,D_2\},\infty)$, using the convention that $(w+\infty)^{-1}=0$, we have
\begin{align}\label{eq:F-general-derivative}
F'(w)=\frac12\left(\frac1w+\frac1{w+t^*(w)}\right).
\end{align}
\end{lemma}
The proof of Lemma~\ref{lem:rate-derivatives} is provided in Appendix~\ref{app:regimes}.

\begin{figure}[tb]
\centering
\begin{tikzpicture}
\begin{axis}[width=.5\linewidth,height=34mm,xmin=-.017,xmax=.617,ymin=.34,ymax=2.16,
xlabel={$D_0$},ylabel={$V_\Sigma$},grid=major,grid style={draw=gray!18},
xtick={0,.2,.3,.4285714,.6},xticklabels={$0$,$1/5$,$3/10$,$3/7$,$3/5$},
ytick={.5,1,1.5,2},yticklabels={$1/2$,$1$,$3/2$,$2$},tick label style={font=\normalsize},scale only axis]
\addplot[black,thick] coordinates {(0,.5) (.2,.5)};
\addplot[black,thick,domain=.2:.42857143,samples=61]{(1+3*x)^2/(8*(1-x)^2)};
\addplot[black,thick] coordinates {(.42857143,2) (.6,2)};
\addplot[black,only marks,mark=*,mark size=1.8pt] coordinates {(.3,.92091837)};
\addplot[black,only marks,mark=*,mark options={fill=white,draw=black},mark size=1.8pt] coordinates {(0,.5) (.6,2)};
\end{axis}
\end{tikzpicture}
\caption{Plot of the sum rate dispersion $V_\Sigma$ as a function of the central distortion level $D_0$ when $S=1$ and $D_1=D_2=0.6$. The filled circle marks $D_0=0.3$ and $V_\Sigma=361/392$. The open circles denote the limiting values as $D_0$ approaches $0$ or $0.6$, since~\eqref{eq:distortion-assumptions} requires $0<D_0<\min\{D_1,D_2\}=0.6$.}
\label{fig:dispersion-regimes}
\end{figure}
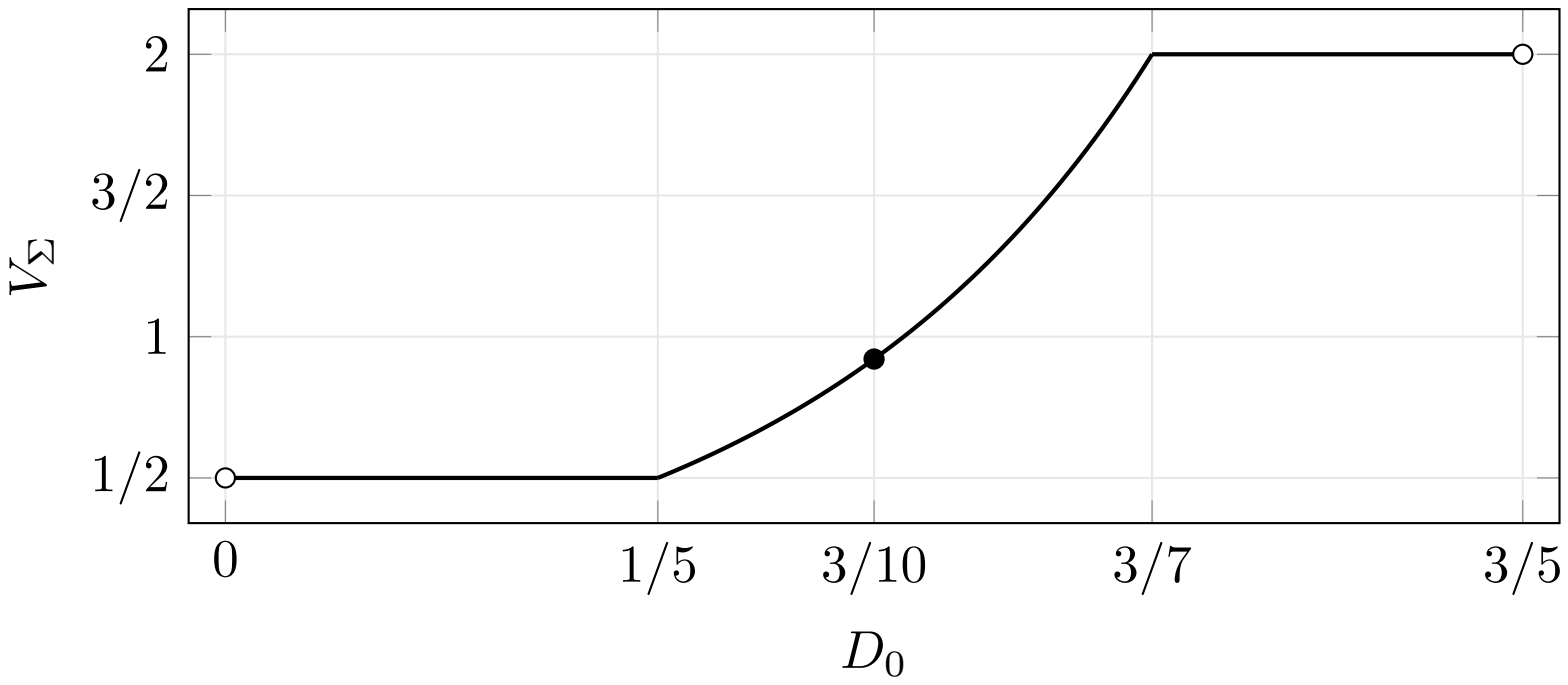

Using~\eqref{eq:F-general-derivative}, define
\begin{align}\label{eq:beta}
\beta_\Sigma:=\sqrt{2}\,S F'(S)=\frac1{\sqrt2}\left(1+\frac{S}{S+t^*(S)}\right).
\end{align}
We adopt the convention $S/(S+\infty)=0$ and define the sum rate dispersion as $V_\Sigma:=\beta_\Sigma^2$. It follows from Lemma~\ref{lem:ozarow-regimes} that
\begin{align}\label{eq:dispersion}
V_\Sigma=
\begin{cases}
1/2,&\text{if }\Delta_\infty(S)\ge0,\\
\tfrac12(1+S/(S+t^*(S)))^2,&\text{if }\Delta_\infty(S)<0<\Delta_0(S),\\
2,&\text{if }\Delta_0(S)\le0.
\end{cases}
\end{align}
In Fig.~\ref{fig:dispersion-regimes}, we plot $V_\Sigma$ as a function of $D_0$ when $S=1$ and $D_1=D_2=0.6$. In this case, we have $d_{\rm c}=1/5$ and $d_{\rm s}=3/7$. When $0<D_0\le 1/5$, the central decoder determines the sum rate and $V_\Sigma=1/2$. As $D_0$ increases from $1/5$ to $3/7$, the sum rate dispersion increases continuously from $1/2$ to $2$. Indeed, substituting $t^*(1)=(3-7D_0)/(5D_0-1)$ from Appendix~\ref{app:examples} into~\eqref{eq:dispersion}, we obtain $V_\Sigma=(1+3D_0)^2/[8(1-D_0)^2]$ for $1/5<D_0<3/7$. When $3/7\le D_0<0.6$, the two corners coincide at $C$ and $V_\Sigma=2$.

\subsection{Second-Order Rate Region}\label{sec:second-results}
Let $z_\varepsilon:=\rmQ^{-1}(\varepsilon)$. Recall that $\partial\calR_{\MD}(S)$ denotes the boundary of the first-order rate region.
\begin{theorem}\label{thm:main}
For any $(R_1^*,R_2^*)\in\partial\calR_{\MD}(S)$ and $\varepsilon\in(0,1)$, the second-order rate region satisfies
\begin{align}\label{eq:main-region-definition}
\calL_{\MD}(R_1^*,R_2^*,\varepsilon)
=\left\{(L_1,L_2)\in\bbR^2:
\begin{array}{ll}
L_i\ge z_\varepsilon/\sqrt2 &\forall\,i\in\calA,\\
L_1+L_2\ge\beta_\Sigma z_\varepsilon &\text{if }\mathsf a_\Sigma=1
\end{array}
\right\}.
\end{align}
Suppose that $F(S)>r_1(S)+r_2(S)$. As shown in Fig.~\ref{fig:md-boundary}(a), cases~(i)--(v) correspond, respectively, to the open vertical ray above $A$, the corner $A$, the relative interior of the line segment joining $A$ and $B$, the corner $B$ and the open horizontal ray to the right of $B$. For each boundary rate pair $(R_1^*,R_2^*)\in\partial\calR_{\MD}(S)$, the second-order rate region consists of all $(L_1,L_2)\in\bbR^2$ satisfying the corresponding constraints below.
\begin{align}\label{eq:five-cases}
\begin{array}{ll}
\text{(i)} & L_1\ge z_\varepsilon/\sqrt2,\\
\text{(ii)} & L_1\ge z_\varepsilon/\sqrt2,\quad L_1+L_2\ge\beta_\Sigma z_\varepsilon,\\
\text{(iii)} & L_1+L_2\ge\beta_\Sigma z_\varepsilon,\\
\text{(iv)} & L_2\ge z_\varepsilon/\sqrt2,\quad L_1+L_2\ge\beta_\Sigma z_\varepsilon,\\
\text{(v)} & L_2\ge z_\varepsilon/\sqrt2.
\end{array}
\end{align}
If $F(S)=r_1(S)+r_2(S)$, cases~(i) and~(v) still apply to the two open rays in Fig.~\ref{fig:md-boundary}(b). At the common corner $C=A=B$, the second-order rate region is
\begin{align}\label{eq:collapsed-corner}
\calL_{\MD}(r_1(S),r_2(S),\varepsilon)
=\big\{(L_1,L_2)\in\bbR^2:L_1\ge z_\varepsilon/\sqrt2,\ L_2\ge z_\varepsilon/\sqrt2\big\}.
\end{align}
\end{theorem}

The proof of Theorem~\ref{thm:main} is provided in Section~\ref{sec:proof-main}. We provide a proof sketch here. The key step is to relate the probability that all three decoders satisfy their distortion constraints to the probability that the source sequence lies in a ball. For each $i\in[2]$, set $R_i=R_i^*+L_i/\sqrt n$ and let $u$ be the largest source variance for which $(R_1,R_2)$ belongs to the first-order region in~\eqref{eq:ozarow-region}. We show that, up to a term of order $\log n/n$ in the empirical power, $u$ is the threshold that determines the optimal joint excess-distortion probability.

For achievability, we construct a single code that satisfies all three distortion constraints for every sequence with empirical power at most $u-K\log n/n$ for some constant $K>0$. We scale each sequence in the ball and append one coordinate so that all the resulting sequences lie on the same sphere. For a fixed point on the sphere, we use the second-moment method to show that two independently generated Gaussian codebooks are likely to contain a suitable pair of codewords. By independently repeating the codebook construction and allowing the encoder to select a different repetition for each point, we cover all points of a sufficiently fine net on the sphere simultaneously. A small margin in the distortion constraints ensures that the same code covers the entire ball.

For the converse, given any code, we consider the set of sequences that satisfy the distortion constraints of all three decoders. When the set has positive volume, we apply the entropy power inequality to a source uniformly distributed over the set to upper bound its volume. Among sets of the same volume, a ball centered at the origin has the largest Gaussian probability, which allows us to upper bound the non-excess-distortion probability of the code. Finally, we expand the active rate constraints around $S$ and apply the Berry--Esseen theorem to the empirical power to obtain the matching second-order bounds.

Theorem \ref{thm:main} reveals the tradeoff between the second-order coding rates of two messages. One might wonder whether an increase in the second-order rate of one message compensates for a decrease in that of the other.  The answer is yes at point $A$ in Fig.~\ref{fig:md-boundary}(a) and no at point $C$ in Fig.~\ref{fig:md-boundary}(b). At both corners, side decoder~1 operates at its first-order limit, so $L_1\ge z_\varepsilon/\sqrt2$. The difference is whether side decoder~2 also operates at its first-order limit. At $A$, we have $R_2^*>r_2(S)$. Hence, for any admissible $L_1$, the sum rate constraint in case~(ii) of~\eqref{eq:five-cases} determines the minimum achievable $L_2$. Increasing $L_1$ by $\delta>0$ decreases the minimum $L_2=\beta_\Sigma z_\varepsilon-L_1$ by $\delta$. At point $C$, we have $R_2^*=r_2(S)$, so side decoder~2 requires $L_2\ge z_\varepsilon/\sqrt2$ regardless of $L_1$. At $C$, the first-order sum rate constraint is also active and $V_\Sigma=2$. Adding the two individual constraints yields $L_1+L_2\ge\sqrt2 z_\varepsilon=\beta_\Sigma z_\varepsilon$ for every $\varepsilon\in(0,1)$. Thus, the second-order sum rate constraint is redundant at $C$.

We next show how Theorem~\ref{thm:main} recovers two known results for Gaussian memoryless sources. In case~(i) of~\eqref{eq:five-cases}, only the first individual rate constraint is active. The condition $L_1\ge z_\varepsilon/\sqrt2$ coincides with the second-order asymptotics for point-to-point lossy source coding at distortion level $D_1$ in~\cite[Theorem~2]{ingberkochman2011} and~\cite[Theorem~40]{kostinaverdu2012}. In Gaussian successive refinement~\cite{rimoldi1994sr}, the first decoder uses the first message at distortion level $D_1$ and the second decoder uses both messages at distortion level $D_0$. There is no requirement on reconstruction from the second message alone. Fix a boundary rate pair of the successive-refinement region $R_1^*\ge r_1(S)$, $R_1^*+R_2^*\ge r_0(S)$ with $R_2^*>0$. To ensure that the second individual rate constraint is inactive and that $F(S)=r_0(S)$, choose $D_2$ such that
\begin{align}\label{eq:sr-choice}
\max\{S+D_0-D_1,\,S e^{-2R_2^*}\}<D_2<S.
\end{align}
Since $D_0<D_1$ and $R_2^*>0$, such a $D_2$ exists. It follows from~\eqref{eq:individual-rates} and~\eqref{eq:sr-choice} that $r_2(S)<R_2^*$. Furthermore, $D_2>S+D_0-D_1$ implies that $\Delta_\infty(S)>0$. Using Lemma~\ref{lem:ozarow-regimes} and~\eqref{eq:beta}, we have $F(S)=r_0(S)$ and $\beta_\Sigma=1/\sqrt2$. Removing side decoder~2 from a multiple-description code cannot increase the joint excess-distortion probability. Hence, cases~(i)--(iii) of~\eqref{eq:five-cases} establish achievability for successive refinement. Conversely, the excess-distortion probability at either remaining decoder is at most the joint excess-distortion probability. Applying the point-to-point Gaussian converse~\cite[Theorem~40]{kostinaverdu2012} to the first message at distortion level $D_1$ yields $L_1\ge z_\varepsilon/\sqrt2$ when $R_1^*=r_1(S)$. Applying the same converse to the pair of messages at distortion level $D_0$ yields $L_1+L_2\ge z_\varepsilon/\sqrt2$ when $R_1^*+R_2^*=r_0(S)$. Together, the two directions recover~\cite[Theorem~14]{zhoutanmotani2017sr}, where the second-order rate of the pair of messages is denoted by $L_2$ and corresponds to $L_1+L_2$ here.

\subsection{Numerical Examples}\label{sec:example}
In this section, using numerical examples, we illustrate the tradeoff between the two second-order coding rates and the convergence of the second-order approximations to the first-order rate region. Throughout this subsection, we set $S=1$ and $\varepsilon=0.1$.

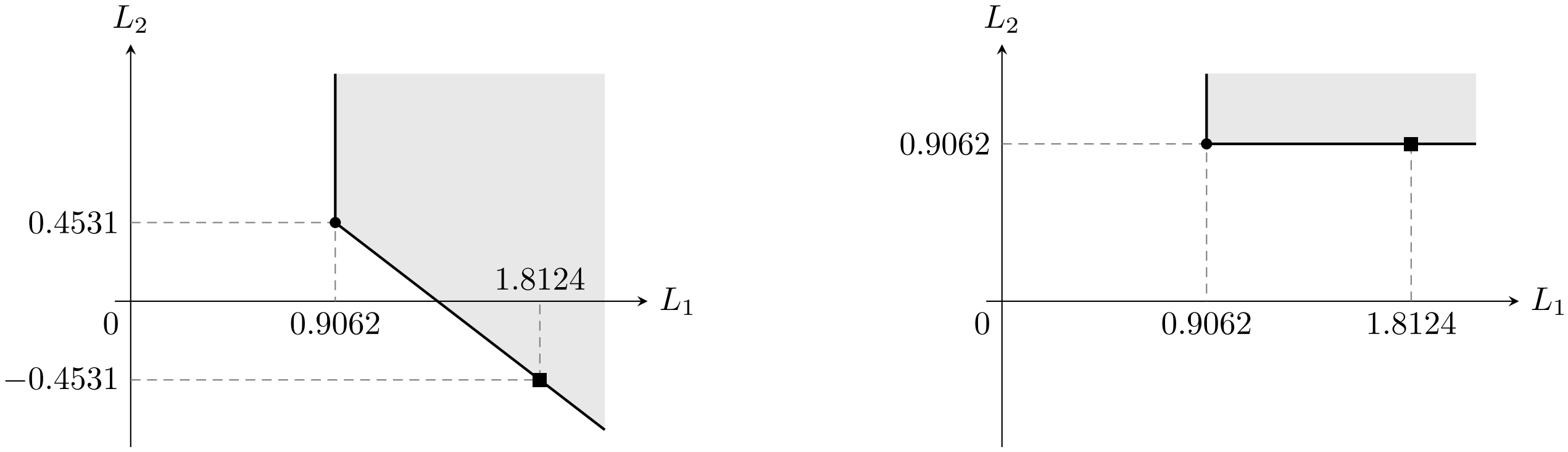
\begin{figure}[tb]
\centering
\begin{minipage}[t]{.485\linewidth}
\centering
\begin{tikzpicture}[x=2.42cm,y=1.86cm,>=stealth,font=\normalsize]
\path[use as bounding box] (-.60,-.93) rectangle (2.52,1.66);
\fill[gray!18] (.90619380,.45309690) -- (.90619380,1.31) -- (2.1,1.31) -- (2.1,-.74070930) -- cycle;
\draw[->] (-.07,0) -- (2.29,0) node[right] {$L_1$};
\draw[->] (0,-.84) -- (0,1.48) node[above] {$L_2$};
\node[below left] at (0,0) {$0$};
\draw[densely dashed,gray] (0,.45309690) node[left,black] {$0.4531$} -- (.90619380,.45309690) -- (.90619380,0) node[below,black] {$0.9062$};
\draw[densely dashed,gray] (1.81238760,-.45309690) -- (1.81238760,0) node[above,black] {$1.8124$};
\draw[densely dashed,gray] (0,-.45309690) node[left,black] {$-0.4531$} -- (1.81238760,-.45309690);
\draw[thick] (.90619380,1.31) -- (.90619380,.45309690) -- (2.1,-.74070930);
\fill (.90619380,.45309690) circle (1.7pt);
\fill (1.81238760,-.45309690) ++(-2.1pt,-2.1pt) rectangle ++(4.2pt,4.2pt);
\end{tikzpicture}
\par\smallskip (a) Corner $A$, $D_0=1/11$
\end{minipage}\hfill
\begin{minipage}[t]{.485\linewidth}
\centering
\begin{tikzpicture}[x=2.42cm,y=1.86cm,>=stealth,font=\normalsize]
\path[use as bounding box] (-.60,-.93) rectangle (2.52,1.66);
\fill[gray!18] (.90619380,.90619380) -- (.90619380,1.31) -- (2.1,1.31) -- (2.1,.90619380) -- cycle;
\draw[->] (-.07,0) -- (2.29,0) node[right] {$L_1$};
\draw[->] (0,-.84) -- (0,1.48) node[above] {$L_2$};
\node[below left] at (0,0) {$0$};
\draw[densely dashed,gray] (0,.90619380) node[left,black] {$0.9062$} -- (.90619380,.90619380) -- (.90619380,0) node[below,black] {$0.9062$};
\draw[densely dashed,gray] (1.81238760,.90619380) -- (1.81238760,0) node[below,black] {$1.8124$};
\draw[thick] (.90619380,1.31) -- (.90619380,.90619380) -- (2.1,.90619380);
\fill (.90619380,.90619380) circle (1.7pt);
\fill (1.81238760,.90619380) ++(-2.1pt,-2.1pt) rectangle ++(4.2pt,4.2pt);
\end{tikzpicture}
\par\smallskip (b) Corner $C$, $D_0=0.3$
\end{minipage}
\caption{Plot of second-order rate regions when $D_1=1/2$, $D_2=1/3$, $S=1$ and $\varepsilon=0.1$ for different values of $D_0$. The circle and square mark the minimum achievable $L_2$ at $L_1=0.9062$ and $L_1=1.8124$, respectively.}
\label{fig:corner-region}
\end{figure}

In Fig.~\ref{fig:corner-region}, we illustrate how the central distortion level $D_0$ affects the tradeoff between the second-order coding rates $L_1$ and $L_2$ when $D_1=1/2$ and $D_2=1/3$. In Fig.~\ref{fig:corner-region}(a), we set $D_0=1/11$, which corresponds to boundary rate pair on corner point $A$ in Fig.~\ref{fig:md-boundary}(a). It follows from case~(ii) of~\eqref{eq:five-cases} and Appendix~\ref{app:examples} that the minimum achievable $L_2$ is $3z_\varepsilon/(2\sqrt2)-L_1$ when $L_1\ge z_\varepsilon/\sqrt2$. As we move from the circle to the square, $L_1$ increases from $0.9062$ to $1.8124$ and the minimum $L_2$ decreases from $0.4531$ to $-0.4531$. A negative $L_2$ is possible since $R_2^*>r_2(1)$ at $A$. In Fig.~\ref{fig:corner-region}(b), we increase $D_0$ to $0.3$. Since $D_0>d_{\rm s}=1/4$, the two corners $(A,B)$ coincide, which leads to boundary rate pair of point  $C$ in Fig.~\ref{fig:md-boundary}(b). It follows from~\eqref{eq:collapsed-corner} that the minimum $L_2$ remains $z_\varepsilon/\sqrt2\approx0.9062$ for the same increase in $L_1$.

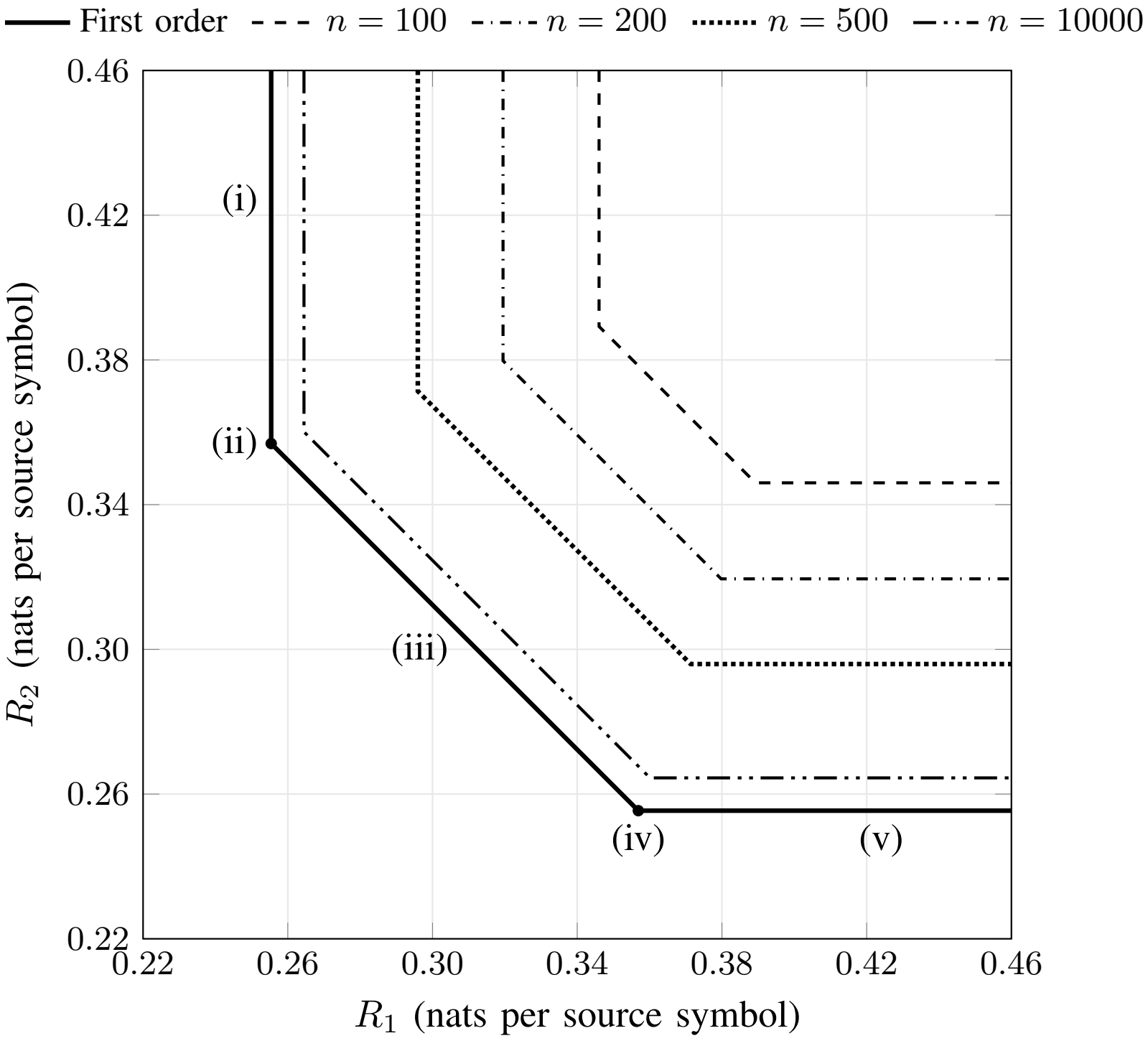
\begin{figure}[tb]
\centering
\begin{tikzpicture}
\begin{axis}[width=80mm,height=80mm,scale only axis,
xmin=.22,xmax=.46,ymin=.22,ymax=.46,
xtick={.22,.26,.30,.34,.38,.42,.46},ytick={.22,.26,.30,.34,.38,.42,.46},
tick label style={font=\small,/pgf/number format/fixed,/pgf/number format/precision=2,/pgf/number format/fixed zerofill},
xlabel={$R_1$ (nats per source symbol)},ylabel={$R_2$ (nats per source symbol)},
grid=major,grid style={draw=gray!18},legend columns=5,
legend style={draw=none,at={(.5,1.02)},anchor=south,font=\small,cells={anchor=west},/tikz/every even column/.append style={column sep=4pt}}]
\addplot[black,solid,very thick,no marks] coordinates {(0.25541281,.46) (0.25541281,0.35688323) (0.35688323,0.25541281) (.46,0.25541281)};
\addlegendentry{First order}
\addplot[black,dashed,thick,no marks] coordinates {(0.34603219,.46) (0.34603219,0.38924730) (0.38924730,0.34603219) (.46,0.34603219)};
\addlegendentry{$n=100$}
\addplot[black,dashdotted,thick,no marks] coordinates {(0.31949039,.46) (0.31949039,0.37976808) (0.37976808,0.31949039) (.46,0.31949039)};
\addlegendentry{$n=200$}
\addplot[black,densely dotted,very thick,no marks] coordinates {(0.29593903,.46) (0.29593903,0.37135688) (0.37135688,0.29593903) (.46,0.29593903)};
\addlegendentry{$n=500$}
\addplot[black,thick,dash pattern=on 6pt off 2pt on 1pt off 2pt on 1pt off 2pt,no marks] coordinates {(0.26447475,.46) (0.26447475,0.36011964) (0.36011964,0.26447475) (.46,0.26447475)};
\addlegendentry{$n=10000$}
\fill (axis cs:.25541281,.35688323) circle (1.5pt);
\fill (axis cs:.35688323,.25541281) circle (1.5pt);
\node[left] at (axis cs:.25541281,.424) {(i)};
\node[left] at (axis cs:.25541281,.35688323) {(ii)};
\node[below left,inner sep=1.5pt] at (axis cs:.30614802,.30614802) {(iii)};
\node[below] at (axis cs:.35688323,.25541281) {(iv)};
\node[below] at (axis cs:.424,.25541281) {(v)};
\end{axis}
\end{tikzpicture}
\caption{Boundary of the first-order rate region (solid) and boundaries of the second-order approximations to the finite-blocklength rate region for different blocklengths when $S=1$, $D_0=0.3$, $D_1=D_2=0.6$ and $\varepsilon=0.1$. Each region lies above and to the right of its boundary. The labels (i)--(v) refer to~\eqref{eq:five-cases}.}
\label{fig:region-convergence}
\end{figure}

In Fig.~\ref{fig:region-convergence}, we illustrate how the second-order approximation approaches the first-order rate region as $n$ increases from $100$ to $200$, $500$ and $10000$. When $D_1=D_2=0.6$ and $D_0=0.3$, we have $r:=r_1(1)=r_2(1)=\tfrac12\log(5/3)$ and $F(1)=\tfrac12\log(245/72)>2r$. Using Theorem~\ref{thm:main}, we approximate the rate region at blocklength $n$ by shifting each first-order constraint by its second-order term. Define the individual and sum rate thresholds as follows.
\begin{align}
r_{\mathrm{side},n}&:=r+\frac{z_\varepsilon}{\sqrt{2n}},\\
r_{\Sigma,n}&:=F(1)+\frac{19z_\varepsilon}{14\sqrt{2n}}.\label{eq:approx-thresholds}
\end{align}
The resulting approximation to the finite-blocklength rate region is
\begin{align}
\calR_n^{(2)}(\varepsilon)&:=\left\{(R_1,R_2)\in\bbR^2:\min\{R_1,R_2\}\ge r_{\mathrm{side},n},\ R_1+R_2\ge r_{\Sigma,n}\right\}.\label{eq:approx-region}
\end{align}
For fixed $(L_1,L_2)$ and a fixed first-order boundary point, substituting $R_i=R_i^*+L_i/\sqrt n$ into~\eqref{eq:approx-region} yields~\eqref{eq:five-cases} since each inactive constraint holds for all sufficiently large $n$. For the four blocklengths shown, $r_{\Sigma,n}-2r_{\mathrm{side},n}=\tfrac12\log(49/40)-9z_\varepsilon/(14\sqrt{2n})>0$. Thus, each boundary has two distinct corners, $(r_{\mathrm{side},n},r_{\Sigma,n}-r_{\mathrm{side},n})$ and $(r_{\Sigma,n}-r_{\mathrm{side},n},r_{\mathrm{side},n})$. As $n$ increases, the boundary of $\calR_n^{(2)}(\varepsilon)$ approaches that of the first-order rate region $\calR_{\MD}(1)$. 

\section{Proof of Second-Order Asymptotics (Theorem~\ref{thm:main})}\label{sec:proof-main}

Fix a blocklength $n\in\bbN$. Both the achievability and converse proofs use the empirical power of the source sequence defined as follows
\begin{align}\label{eq:random-empirical-power}
\hatS_n:=\frac{1}{n}\sum_{k\in[n]} X_k^2.
\end{align}
Recall that the source sequence $X^n$ is generated i.i.d. from $P_X=\calN(0,S)$. Fix any $k\in[n]$. It follows that $\bbE[X_k^2]=S$ and $\bbE[X_k^4]=3S^2$. Furthermore, the random variables $\{X_k^2-S\}_{k\in[n]}$ are i.i.d. with mean zero, variance $2S^2$ and finite third absolute moment since $\bbE[X_k^6]=15S^3$. Thus,
\begin{align}
\bbE[\hatS_n]&=S,\label{eq:empirical-power-mean}\\
\var(\hatS_n)&=\frac{1}{n^2}\sum_{k\in[n]}\var(X_k^2)=\frac{2S^2}{n}.\label{eq:empirical-power-moments}
\end{align}
Furthermore, it follows from the Berry--Esseen theorem~\cite{berry1941accuracy,esseen1942liapounoff} (see also \cite[Theorem~13]{kostinaverdu2012}) that there exists a constant $C_{\rm BE}\in\bbR_+$ such that for each $n\in\bbN$,
\begin{align}\label{eq:power-be}
\sup_{v\in\bbR}\left|\Pr\{\hatS_n>v\}-\rmQ\left(\frac{\sqrt n(v-S)}{\sqrt{2}\,S}\right)\right|\le\frac{C_{\rm BE}}{\sqrt n}.
\end{align}
Since the bound in~\eqref{eq:power-be} is uniform in $v$, we can apply it to the different thresholds that arise in the achievability and the converse proofs, both of which depend on $n$.

\subsection{Achievability}\label{sec:cover}\label{sec:second-ach}
To prove the achievability part of Theorem~\ref{thm:main}, we first determine the largest source power consistent with a prescribed rate pair. Let $D_{\max}:=\max\{D_1,D_2\}$. Recall the definitions of $r_i(\cdot)$ in~\eqref{eq:individual-rates} and $F(\cdot)$ in~\eqref{eq:sum rate}. Given nonnegative real numbers $(R_1,R_2)\in\bbR_{+,0}^2$, denote the set of powers satisfying the three rate constraints in~\eqref{eq:ozarow-region} by
\begin{align}
\calW(R_1,R_2):=\{w\in\bbR_+:~w>D_{\max},~r_1(w)\le R_1,\ r_2(w)\le R_2,\ F(w)\le R_1+R_2\}.
\end{align}
{Given a rate pair} $(R_1,R_2)\in\bbR_{+,0}^2$ such that $\calW(R_1,R_2)\ne\varnothing$, define
\begin{align}\label{eq:merged-cutoff}
u(R_1,R_2):=\max\calW(R_1,R_2).
\end{align}
We now explain why the maximum exists. Fix $w_0\in\calW(R_1,R_2)$. Since $r_1(w)\le R_1$ implies $w\le D_1e^{2R_1}$, it suffices to maximize over $\calW(R_1,R_2)\cap[w_0,D_1e^{2R_1}]$. The intersection is nonempty and compact by the continuity of functions $r_1(\cdot)$, $r_2(\cdot)$ and $F(\cdot)$. Note that at least one constraint is active at $u(R_1,R_2)$ since otherwise we could increase the power $w\in\bbR_+$.

For the second-order analysis, fix any first-order boundary rate pair $(R_1^*,R_2^*)\in\partial\calR_{\MD}(S)$ and choose any $w_0\in(D_{\max},S)$. It follows from the definitions in  \eqref{eq:individual-rates} and~\eqref{eq:F-general-derivative} that $r_1(\cdot)$, $r_2(\cdot)$ and $F(\cdot)$ are strictly increasing, which implies 
\begin{align}
r_i(w_0)<r_i(S)\le R_i^*,\quad i\in[2],\qquad F(w_0)<F(S)\le R_1^*+R_2^*.
\end{align}
Thus, for any fixed $(L_1,L_2)\in\bbR^2$, $w_0\in\calW(R_1^*+L_1/\sqrt n,R_2^*+L_2/\sqrt n)$ for sufficiently large $n$. For bounded rates $(R_1,R_2)\in\bbR_+^2$ such that $u(R_1,R_2)$ lies in a fixed compact subinterval of $(D_{\max},\infty)$, we show that for all sufficiently large $n$, a single $(n,M_1,M_2)$-code with $\log M_i\le nR_i$ for each $i\in[2]$ covers every source sequence with empirical power at most $u(R_1,R_2)-K\log n/n$ where the constant $K\in\bbR_+$ will be specified. To do so, we first choose a Gaussian test channel at a power slightly below $u(R_1,R_2)$. Subsequently, we construct independent pairs of codebooks and analyze the probability of finding a suitable pair of codewords for each point on a sphere. Finally, we upper bound the joint excess-distortion probability and apply the Berry-Esseen theorem to yield the desired second-order achievability bound.

\subsubsection{Gaussian Test Channel}\label{sec:optimizers}\label{sec:gaussian-geometry}

Let $R_{\max}\in\bbR_+$ be a finite real number and let $\calK\subset(D_{\max},\infty)$ be a compact interval. Fix any rate pair $(R_1,R_2)$ such that $\max_{i\in[2]}R_i\le R_{\max}$ and $u(R_1,R_2)\in\calK$. Define $h_n:=8\log n/n$ and $A_i:=R_i-h_n$ for each $i\in[2]$. Choose real numbers $(w_-,w_+)\in\bbR_+^2$ such that
\begin{align}\label{eq:power-interval}
D_{\max}<w_-<\min\calK\le\max\calK<w_+.
\end{align}
Let $\ell:=1/(2w_+)$ and define the variable
\begin{align}\label{eq:rate-budget-selection}
w:=u(R_1,R_2)-\frac{2h_n}{\ell}.
\end{align}
We first show that $(A_1,A_2)\in\calR_{\MD}(w)$. Since $u(R_1,R_2)\in\calK$, we have $[w,u(R_1,R_2)]\subseteq[w_-,w_+]$ for all sufficiently large $n$. It follows from \eqref{eq:individual-rates} and \eqref{eq:F-general-derivative} that for any $s\in[w,u(R_1,R_2)]$ and $i\in[2]$,
\begin{align}\label{eq:slope-bounds}
\ell=\frac{1}{2w_+}\le r_i'(s)=\frac{1}{2s}\le F'(s).
\end{align}
It follows from~\eqref{eq:rate-budget-selection} that $\ell(u(R_1,R_2)-w)=2h_n$. Combining the identity with~\eqref{eq:slope-bounds} and $(R_1,R_2)\in\calR_{\MD}(u(R_1,R_2))$, we obtain
\begin{align}\label{eq:budget-firstorder-feasible}
r_i(w)&=r_i(u(R_1,R_2))-\int_w^{u(R_1,R_2)} r_i'(s)\,\mathrm{d}s\le R_i-2h_n\le A_i,\qquad i\in[2],\\
\label{eq:budget-sum-feasible}
F(w)&=F(u(R_1,R_2))-\int_w^{u(R_1,R_2)} F'(s)\,\mathrm{d}s\le R_1+R_2-2h_n=A_1+A_2.
\end{align}

Recall the definitions of $\Delta_\infty(w)$ and $\Delta_0(w)$ in~\eqref{eq:branch-conditions} and~\eqref{eq:branch-zero}, respectively. The proof of Lemma~\ref{lem:ozarow-regimes} in Appendix~\ref{app:regimes} applies to every $w>D_{\max}$. Using $w$ in~\eqref{eq:rate-budget-selection} and $A_i=R_i-h_n$ for $i\in[2]$, we choose the target side distortions {$(\delta_1,\delta_2)\in\bbR_+^2$} and a covariance $c_W\in[-w,0]$ for three cases as follows:
\begin{enumerate}
\item If $\Delta_\infty(w)\ge0$, let $\delta_1=\max\{we^{-2A_1},w+D_0-D_2\}$, $\delta_2=w+D_0-\delta_1$ and $c_W=-w$.
\item If $\Delta_\infty(w)<0<\Delta_0(w)$, let $\delta_i=D_i$ for each $i\in[2]$ and $c_W=-wt^*(w)/(w+t^*(w))$.
\item If $\Delta_0(w)\le0$, let $\delta_i=D_i$ for each $i\in[2]$ and $c_W=0$.
\end{enumerate}
In the first case, we have $we^{-2A_1}\le D_1$ from~\eqref{eq:budget-firstorder-feasible} and $w+D_0-D_2\le D_1$ from~\eqref{eq:branch-conditions}. Thus, $\delta_1\le D_1<w$. Since $\delta_1\ge w+D_0-D_2$, we also have $0<\delta_2\le D_2<w$. Hence, in all three cases, we have $0<\delta_i<w$ for each $i\in[2]$. Now, for each $i\in[2]$, define constants
\begin{align}\label{eq:design-variances}
a_i:=\frac{w\delta_i}{w-\delta_i}.
\end{align}
We next show that $\Delta:=a_1a_2-c_W^2$ is positive. In the first case, substituting~\eqref{eq:design-variances} and using $\delta_1+\delta_2=w+D_0$, we have
\begin{align}\label{eq:central-noise-determinant}
\Delta=\frac{w^2\big(\delta_1\delta_2-(w-\delta_1)(w-\delta_2)\big)}{(w-\delta_1)(w-\delta_2)}=\frac{w^3D_0}{(w-\delta_1)(w-\delta_2)}>0.
\end{align}
In the second case, let $t=t^*(w)$ and $\kappa:=-c_W=wt/(w+t)$. It follows from~\eqref{eq:design-variances} that $a_i+\kappa=w^2(D_i+t)/((w-D_i)(w+t))$ for each $i\in[2]$. Thus,
\begin{align}\label{eq:coupled-noise-ratio}
\frac{\Delta}{(a_1+\kappa)(a_2+\kappa)}
&=1-\sum_{i\in[2]}\frac{\kappa}{a_i+\kappa}\\
&=1-\frac{t}{w}\left((w+t)\sum_{i\in[2]}\frac{1}{D_i+t}-2\right)\\
&=\frac{D_0(w+t)}{w(D_0+t)}>0,\label{eq:coupled-noise-positive}
\end{align}
where the last equality follows from $\partial_t\phi(w,t)=0$ and~\eqref{eq:phi-shape-derivative}. In the third case, $c_W=0$ and hence $\Delta=a_1a_2>0$.

Let $X^{(w)}\sim\calN(0,w)$ and let $(W_1,W_2)$ be a pair of zero-mean jointly Gaussian random variables independent of $X^{(w)}$ with $\var(W_i)=a_i$ for $i\in[2]$ and $\cov(W_1,W_2)=c_W$. For each $i\in[2]$, let $U_i:=X^{(w)}+W_i$ and $b_i:=w+a_i$. Let $q:=w+c_W$. Thus, the covariance matrix of $(X^{(w)},U_1,U_2)^{\mathsf T}$ satisfies
\begin{align}\label{eq:target-entries}
\bGamma=\begin{pmatrix} w&w&w\\ w&b_1&q\\ w&q&b_2\end{pmatrix}.
\end{align}
For each $i\in[2]$, the minimum mean squared error of estimating $X^{(w)}$ from $U_i$ alone is
\begin{align}\label{eq:geo-mmse}
\sigma_i^2:=\var(X^{(w)}\mid U_i)=\frac{wa_i}{w+a_i},
\end{align}
while that for estimating $X^{(w)}$ from $(U_1,U_2)$ is
\begin{align}\label{eq:optimizer-central}
\sigma_0^2:=\var(X^{(w)}\mid U_1,U_2)=\left(\frac1w+\frac{a_1+a_2-2c_W}{\Delta}\right)^{-1}.
\end{align}
Since $U_i=X^{(w)}+W_i$ for each $i\in[2]$ and $(W_1,W_2)$ is independent of $X^{(w)}$, we have $h(U_i\mid X^{(w)})=h(W_i)$ and $h(U_1,U_2\mid X^{(w)})=h(W_1,W_2)$. Using the Gaussian differential entropy formula and the fact that the determinant of the covariance matrix of $(W_1,W_2)^{\mathsf T}$ is $\Delta$, we obtain
\begin{align}\label{eq:geo-exp-ind}
E_i&:=I(X^{(w)};U_i)=h(U_i)-h(W_i)=\frac12\log\frac{b_i}{a_i},\qquad i\in[2],\\
\label{eq:geo-exp-sum}
E_{12}&:=I(X^{(w)};U_1,U_2)+I(U_1;U_2)=h(U_1)+h(U_2)-h(W_1,W_2)=\frac12\log\frac{b_1b_2}{\Delta}.
\end{align}

\begin{lemma}\label{lem:all-optimizers}
The following claims hold.
\begin{enumerate}
\item The conditional variances in~\eqref{eq:geo-mmse} and~\eqref{eq:optimizer-central} satisfy $\sigma_i^2=\delta_i\le D_i$ for each $i\in[2]$ and $\sigma_0^2\le D_0$.
\item The mutual information terms in~\eqref{eq:geo-exp-ind} satisfy $E_i\le A_i$ for each $i\in[2]$.
\item The sum of the mutual information terms in~\eqref{eq:geo-exp-sum} satisfies
\begin{align}\label{eq:channel-feasible}
E_{12}=F(w)\le A_1+A_2.
\end{align}
\end{enumerate}
\end{lemma}
The proof of Lemma~\ref{lem:all-optimizers} is provided in Appendix~\ref{app:channels}. In the next subsection, we will use the marginal distributions of $U_1$ and $U_2$ to generate the two codebooks independently. In Section~\ref{sec:ach-analysis}, we use the bounds on ${\sigma_j^2}$ to control the squared errors in~\eqref{eq:distortion-grampair} and the bounds on $E_i$ and $E_{12}$ to show that the encoder can find a suitable pair of codewords. 

{Given $i\in[2]$, define the reconstruction coefficient for side decoder $i$ as}
\begin{align}\label{eq:linear-coefficients}
\alpha_i:=\frac{w}{b_i}.
\end{align}

Since $a_1>0$ and $\Delta>0$, the covariance matrix of $(W_1,W_2)^{\mathsf T}$ is positive definite. By independence, adding $X^{(w)}$ to both components adds the positive semidefinite matrix $w\left(\begin{smallmatrix}1&1\\1&1\end{smallmatrix}\right)$ to the noise covariance matrix. Hence, the covariance matrix of $(U_1,U_2)^{\mathsf T}$, which equals $\left(\begin{smallmatrix}b_1&q\\q&b_2\end{smallmatrix}\right)$, is positive definite and thus invertible. For the central decoder, define
\begin{align}\label{eq:linear-central-coefficients}
\begin{pmatrix}\alpha_{01}\\ \alpha_{02}\end{pmatrix}
:=\begin{pmatrix}b_1&q\\q&b_2\end{pmatrix}^{-1}
\begin{pmatrix}w\\w\end{pmatrix}.
\end{align}

In the following lemma, we establish several properties of the covariance matrix $\bGamma$ in~\eqref{eq:target-entries} and the constants in~\eqref{eq:linear-coefficients} and~\eqref{eq:linear-central-coefficients}.
\begin{lemma}\label{lem:uniform-covariance}
There exist constants $(\lambda,\Lambda)\in\bbR_+^2$ that depend on $w_-$, $w_+$, $D_{\max}$ and $R_{\max}$, satisfying $\lambda<\Lambda$, such that the following claims hold for all sufficiently large $n$.
\begin{enumerate}
\item The covariance matrix $\bGamma$ is positive definite and satisfies
\begin{align}\label{eq:compactness-spectral-bounds}
\lambda\bI_3\preceq\bGamma\preceq\Lambda\bI_3.
\end{align}
\item All eigenvalues of each principal submatrix of $\bGamma$ lie in $[\lambda,\Lambda]$.
\item The constants in~\eqref{eq:linear-coefficients} and~\eqref{eq:linear-central-coefficients} satisfy
\begin{align}\label{eq:uniform-alpha}
\max_{i\in[2]}\max\{|\alpha_i|,|\alpha_{0i}|\}\le C_\alpha:=\frac{\sqrt{2}\,w_+}{\lambda}.
\end{align}
\end{enumerate}
\end{lemma}
The proof of Lemma~\ref{lem:uniform-covariance} is provided in Appendix~\ref{app:channels}. We use the coefficient bound in~\eqref{eq:uniform-alpha} to control the distortion at each decoder and the eigenvalue bounds to estimate the probability of finding a suitable codeword pair in Section~\ref{sec:ach-analysis}.

\subsubsection{Coding Scheme}\label{sec:scheme}
A key step is that we independently generate several pairs of codebooks and we refer to the generation of one pair as a repetition. For the covering argument, we append one coordinate to each scaled source sequence so that all the resultant sequences lie on the same sphere. Thus, we generate codewords of length $m:=n+1$ and use their first $n$ coordinates for encoding and decoding. Let $\bP_n:=[\bI_n,\bzero_n]$ denote the $n\times m$ matrix that maps a vector in $\bbR^m$ to its first $n$ coordinates. 

Recall the definition of $C_\alpha$ in~\eqref{eq:uniform-alpha}. To account for the errors in approximating the source sequence and the inner products, define constants 
\begin{align}
B_{\rm G}&:=4C_\alpha+4C_\alpha^2,\\
\xi&:=\frac{B_{\rm G}+2\sqrt{D_{\max}+B_{\rm G}}+1}{D_0},\label{eq:scale-choice}\\
\label{eq:scale}
s_m&:=1+\frac{\xi}{m}.
\end{align}
Let $N_m:=m^2$ denote the number of repetitions, $K_i:=\lceil m^2 e^{m A_i}\rceil$ the size of each codebook for message $i\in[2]$ and recall from \eqref{eq:target-entries} that $b_i=w+a_i$ is the variance of $U_i$. For each $r\in[N_m]$ and $i\in[2]$, we generate codewords
\begin{align}\label{eq:codeword-gen}
U_{i,r}^m(k_i)\sim\calN(\bzero_m,b_i \bI_m),\qquad k_i\in[K_i],
\end{align}
independently of the source and across all triples $(i,r,k_i)$. Given a realization $u_{i,r}^m(k_i)$, define
\begin{align}\label{eq:projected-word}
y_{i,r}^n(k_i):=\sqrt{\frac{n}{ms_m}}\,\bP_n u_{i,r}^m(k_i).
\end{align}
All terminals know the codebooks and the reconstruction coefficients in~\eqref{eq:linear-coefficients} and~\eqref{eq:linear-central-coefficients}. Since the encoder specifies both the repetition index $r$ and the codeword index $k_i$ in message $i\in[2]$, we have $M_i:=N_mK_i$. In particular, specifying $r$ requires $2\log(n+1)$ nats in each message. Thus, for sufficiently large $n$, using the definitions of $(K_i,m,N_m)$, we have
\begin{align}
\log M_i&\le mA_i+4\log m+\log 2 \\
&\le nR_i-8\log n+R_{\max}+4\log(n+1)+\log 2\\
&\le nR_i,\label{eq:repeat-overhead}
\end{align}
where the first inequality follows from $\lceil m^2e^{mA_i}\rceil\le 2m^2e^{mA_i}$. Indeed, it follows from~\eqref{eq:budget-firstorder-feasible} that $A_i\ge r_i(w)>0$. For the second inequality, recall from Section~\ref{sec:optimizers} that $A_i=R_i-h_n$ with $h_n=8\log n/n$. Thus, $mA_i=nR_i-8\log n+A_i\le nR_i-8\log n+R_{\max}$. The last inequality holds since $4\log(n+1)+R_{\max}+\log 2\le 8\log n$ for all sufficiently large $n$.

We next specify the encoding and decoding operations. Given a source sequence $x^n\in\bbR^n$, the encoder searches for a triple $(r,k_1,k_2)\in[N_m]\times[K_1]\times[K_2]$ such that
\begin{align}\label{eq:encoding-side}
d\bigl(x^n,\alpha_i y_{i,r}^n(k_i)\bigr)&\le D_i,~\forall~ i\in[2],\\
\label{eq:encoding-pair}
d\bigl(x^n,\alpha_{01}y_{1,r}^n(k_1)+\alpha_{02}y_{2,r}^n(k_2)\bigr)&\le D_0.
\end{align}
If such a triple exists, the encoder selects lexicographically the first such triple and, for each $i\in[2]$, sends the message
\begin{align}\label{eq:two-labels}
j_i=(r-1)K_i+k_i.
\end{align}
If no triple satisfies both~\eqref{eq:encoding-side} and~\eqref{eq:encoding-pair}, the encoder transmits the default message $(j_1,j_2)=(1,1)$. For each $i\in[2]$, side decoder $i$ uses $j_i$ alone to recover the repetition index $\nu_i:=1+\lfloor(j_i-1)/K_i\rfloor$ and the codeword index $k_i=j_i-(\nu_i-1)K_i$, and reconstructs the source sequence as
\begin{align}\label{eq:side-reconstruction}
\hat x_i^n=\alpha_i y_{i,\nu_i}^n(k_i).
\end{align}
Given $(j_1,j_2)$, the central decoder recovers $(\nu_i,k_i)$ from $j_i$ for each $i\in[2]$ as above and reconstructs the source sequence as
\begin{align}\label{eq:central-reconstruction}
\hat x_0^n=\alpha_{01}y_{1,\nu_1}^n(k_1)+\alpha_{02}y_{2,\nu_2}^n(k_2).
\end{align}

\subsubsection{Distortion Analysis}\label{sec:ach-analysis}

Fix a realization of the codebooks and denote the resulting code by $\mathsf C$. If the encoder finds a triple satisfying~\eqref{eq:encoding-side} and~\eqref{eq:encoding-pair}, all three decoders meet their distortion constraints. Conversely, if no such triple exists, even $(1,1,1)$ violates at least one constraint. Hence, $\calE_n(\mathsf C)$ consists precisely of the sequences for which the search fails. Recall $w$ in~\eqref{eq:rate-budget-selection} and $s_m$ in~\eqref{eq:scale}. Define
\begin{align}\label{eq:lifted-ball}
\calB_n:=\{x^n\in\bbR^n:\|x^n\|^2\le nw/s_m\}.
\end{align}
It follows from the definition of the empirical power $\hatS_n$ in~\eqref{eq:random-empirical-power} that
\begin{align}\label{eq:ball-error-split}
\mathrm{P}_{\mathrm{e},n}(\mathsf C)
\le\Pr\{\hatS_n>w/s_m\}+P_X^n\bigl(\calB_n\cap\calE_n(\mathsf C)\bigr).
\end{align}

We prove in three steps that there exists a single code $\mathsf C$ for which $\calB_n\cap\calE_n(\mathsf C)=\varnothing$, so that the second term in~\eqref{eq:ball-error-split} vanishes.

\emph{Step 1. A sufficient condition for one pair of codewords to cover nearby sequences.} We map $\calB_n$ into the sphere
\begin{align}\label{eq:ball-sphere}
\calS_m(w):=\{z^m\in\bbR^m:\|z^m\|^2=mw\}.
\end{align}
It follows from~\eqref{eq:random-empirical-power} and~\eqref{eq:lifted-ball} that $X^n\in\calB_n$ if and only if $\hatS_n\le w/s_m$. For a realization $x^n$, the same condition ensures that the last coordinate in the following mapping is real. Given $x^n\in\calB_n$, define
\begin{align}\label{eq:lift}
x_+^m:=\left(\sqrt{\frac{ms_m}{n}}\,x^n,\quad
\sqrt{mw-\frac{ms_m}{n}\|x^n\|^2}\right)\in\bbR^m.
\end{align}
It follows that $\|x_+^m\|^2=mw$. Recall that $\bP_n=[\bI_n,\bzero_n]$ retains the first $n$ coordinates of a vector in $\bbR^m$. Since $x^n=\sqrt{n/(ms_m)}\,\bP_nx_+^m$, we can recover $x^n$ by the same projection and scaling as in~\eqref{eq:projected-word}. 

Fix any $z^m\in\calS_m(w)$. It follows from~\eqref{eq:side-reconstruction} and~\eqref{eq:central-reconstruction} that each side reconstruction is linear in its projected codeword and the central reconstruction is linear in both projected codewords. Before the projection and scaling in~\eqref{eq:projected-word}, the corresponding squared errors at $z^m$ therefore depend only on the inner products among $z^m$, $u_1^m$ and $u_2^m$. We therefore seek a pair of codewords $(u_1^m,u_2^m)$ for which the normalized Gram matrix of $(z^m,u_1^m,u_2^m)$ approximates the covariance matrix $\bGamma$ of $(X^{(w)},U_1,U_2)$ in~\eqref{eq:target-entries}. Let $u_0^m=z^m$ and define $g_{jk}:=\lrangle{u_j^m}{u_k^m}/m$ for each $(j,k)\in[0:2]^2$. Since $g_{00}=w$ and $g_{jk}=g_{kj}$, it suffices to constrain five entries. For each $i\in[2]$, we require $g_{0i}$ and $g_{ii}$ to approximate $w$ and $b_i=w+a_i$, respectively. The remaining entry $g_{12}$ must approximate $q=w+c_W$. To do so, for each $i\in[2]$, define the set of codewords with the desired empirical power and inner product with $z^m$ as
\begin{align}\label{eq:marginal-gram-event-v8}
\calH_i(z^m):=\Bigl\{u^m\in\bbR^m:
\bigl|\lrangle{z^m}{u^m}/m-w\bigr|\le 1/m,\quad
\bigl|\|u^m\|^2/m-b_i\bigr|\le 1/m\Bigr\}.
\end{align}
For the central decoder, we further impose a constraint on the inner product between the two codewords and define
\begin{align}\label{eq:admissible-event}
\calG(z^m):=\Bigl\{(u_1^m,u_2^m)\in\calH_1(z^m)\times\calH_2(z^m):
\bigl|\lrangle{u_1^m}{u_2^m}/m-q\bigr|\le 1/m\Bigr\}.
\end{align}
Fix any $(u_1^m,u_2^m)\in\calG(z^m)$ and let $\hat z_i^m:=\alpha_i u_i^m$ for each $i\in[2]$ and $\hat z_0^m:=\alpha_{01}u_1^m+\alpha_{02}u_2^m$. {Recall from~\eqref{eq:geo-mmse} and~\eqref{eq:optimizer-central} that $\sigma_i^2=\var(X^{(w)}\mid U_i)$ for each $i\in[2]$ and $\sigma_0^2=\var(X^{(w)}\mid U_1,U_2)$.} Expanding the squared errors for the side decoders, we have
\begin{align}\label{eq:side-Gram-error-step}
\frac1m\|z^m-\hat z_i^m\|^2=w-2\alpha_i g_{0i}+\alpha_i^2 g_{ii}
\le \sigma_i^2+\frac{2|\alpha_i|+\alpha_i^2}{m},\qquad i\in[2].
\end{align}
Similarly, for the central decoder, we have
\begin{align}
\frac1m\|z^m-\hat z_0^m\|^2
&=w-2\alpha_{01}g_{01}-2\alpha_{02}g_{02}
+\alpha_{01}^2g_{11}+2\alpha_{01}\alpha_{02}g_{12}+\alpha_{02}^2g_{22}\\*
&\le \sigma_0^2+\frac{2(|\alpha_{01}|+|\alpha_{02}|)+(|\alpha_{01}|+|\alpha_{02}|)^2}{m}
\label{eq:central-Gram-error-step}.
\end{align}
The inequalities in~\eqref{eq:side-Gram-error-step} and~\eqref{eq:central-Gram-error-step} follow from the entrywise bounds in~\eqref{eq:marginal-gram-event-v8} and~\eqref{eq:admissible-event} and the reconstruction coefficients in~\eqref{eq:linear-coefficients} and~\eqref{eq:linear-central-coefficients}. It follows from~\eqref{eq:uniform-alpha} that $|\alpha_{01}|+|\alpha_{02}|\le 2C_\alpha$ and $|\alpha_i|\le C_\alpha$. Hence, both error terms are at most $B_{\rm G}/m$. Thus, by Lemma~\ref{lem:all-optimizers},
\begin{align}\label{eq:distortion-grampair}
\frac1m\|z^m-\hat z_j^m\|^2\le D_j+\frac{B_{\rm G}}{m},\qquad j\in[0:2].
\end{align}

Suppose that the pair in $\calG(z^m)$ occurs in repetition $r$, i.e., $u_i^m=u_{i,r}^m(k_i)$ for each $i\in[2]$. For a fixed $z^m$, we need only cover those $x^n\in\calB_n$ for which $\|x_+^m-z^m\|\le 1/\sqrt m$. In Step~3, the net in~\eqref{eq:net-cardinality} provides at least one such $z^m$ for each $x^n\in\calB_n$, and~\eqref{eq:net-all-covered} ensures that a single realization of the codebooks contains a suitable pair for every net point.

Fix any $x^n\in\calB_n$ with $\|x_+^m-z^m\|\le 1/\sqrt m$. It follows from~\eqref{eq:projected-word}, \eqref{eq:side-reconstruction} and~\eqref{eq:central-reconstruction} that the reconstructions corresponding to $(r,k_1,k_2)$ satisfy $\hat x_j^n=\sqrt{n/(ms_m)}\,\bP_n\hat z_j^m$ for each $j\in[0:2]$. Thus, for each $j\in[0:2]$,
\begin{align}
d(x^n,\hat x_j^n)
&=\frac{\|\bP_n(x_+^m-\hat z_j^m)\|^2}{ms_m}
\le\frac{(\|x_+^m-z^m\|+\|z^m-\hat z_j^m\|)^2}{ms_m}\label{eq:lift-projection}\\
&\le \frac{1}{s_m}\left(\frac1m+\sqrt{D_j+\frac{B_{\rm G}}{m}}\right)^2\label{eq:lift-net-error}\\
&\le \frac{1}{s_m}\left(D_j+\frac{B_{\rm G}+2\sqrt{D_{\max}+B_{\rm G}}+1}{m}\right)
\le D_j,\label{eq:net-distortion-expansion}
\end{align}
where~\eqref{eq:lift-projection} follows from $\|\bP_n v^m\|\le\|v^m\|$ for every $v^m\in\bbR^m$ and the triangle inequality, \eqref{eq:lift-net-error} follows from the inequality $\|x_+^m-z^m\|\le 1/\sqrt m$ and the result~\eqref{eq:distortion-grampair}, and \eqref{eq:net-distortion-expansion} follows from ~\eqref{eq:scale-choice} and~\eqref{eq:scale}, which imply that $D_j+\xi D_0/m\le D_j(1+\xi/m)=D_js_m$.

\emph{Step 2. Failure probability at one point in one repetition.} Fix $z^m\in\calS_m(w)$ and $r\in[N_m]$. Given $(k_1,k_2)\in[K_1]\times[K_2]$, define the event
\begin{align}\label{eq:pair-event}
\calF_{r,k_1,k_2}(z^m):=\bigl\{(U_{1,r}^m(k_1),U_{2,r}^m(k_2))\in\calG(z^m)\bigr\}.
\end{align}
The number of pairs satisfying all five constraints is
\begin{align}\label{eq:pair-count}
T_r(z^m):=\sum_{k_1\in[K_1]}\sum_{k_2\in[K_2]}\bone\{\calF_{r,k_1,k_2}(z^m)\}.
\end{align}
{
Given $(k_1,k_2)\in[K_1]\times[K_2]$, define
\begin{align}
p_i&:=\Pr\{U_{i,r}^m(k_i)\in\calH_i(z^m)\},\qquad i\in[2],\label{eq:side-probability-def}\\
p_{12}&:=\Pr\{\calF_{r,k_1,k_2}(z^m)\}.\label{eq:pair-probability-def}
\end{align}
It follows from~\eqref{eq:codeword-gen} that $p_i$ and $p_{12}$ do not depend on the indices. To handle two pairs with a common index, e.g., $(k_1,k_2)$ and $(k_1,k_2')$ with $k_2\ne k_2'$, we condition on the common codeword. Given $(u_1^m,u_2^m)\in(\bbR^m)^2$, define
\begin{align}
\pi_1(u_1^m)&:=\Pr\{(u_1^m,U_{2,r}^m(k_2))\in\calG(z^m)\},\label{eq:completion-one-def}\\
\pi_2(u_2^m)&:=\Pr\{(U_{1,r}^m(k_1),u_2^m)\in\calG(z^m)\}.\label{eq:completion-two-def}
\end{align}
For each $i\in[2]$, if $u_i^m\notin\calH_i(z^m)$, no choice of the other codeword can yield a pair in $\calG(z^m)\subseteq\calH_1(z^m)\times\calH_2(z^m)$. Hence, $\pi_i(u_i^m)=0$ in that case.
}

Recall $E_i$ and $E_{12}$ in~\eqref{eq:geo-exp-ind} and~\eqref{eq:geo-exp-sum}, respectively. The estimates below hold uniformly over $z^m\in\calS_m(w)$ and the rate pairs specified in Section~\ref{sec:optimizers}, and the estimate for $\pi_i$ is uniform over $u_i^m\in\calH_i(z^m)$.
\begin{lemma}\label{lem:sharp-probabilities}
For sufficiently large $n$, the following claims hold.
\begin{enumerate}
\item For each $i\in[2]$, we have
\begin{align}\label{eq:sharp-side-prob}
p_i\asymp m^{-1}e^{-mE_i}.
\end{align}
\item For each $i\in[2]$ and $u_i^m\in\calH_i(z^m)$, we have
\begin{align}\label{eq:sharp-completion-prob}
\pi_i(u_i^m)\asymp m^{-3/2}e^{-m(E_{12}-E_i)}.
\end{align}
\item For a pair of independently generated codewords, we have
\begin{align}\label{eq:sharp-pair-prob}
p_{12}\asymp m^{-5/2}e^{-mE_{12}}.
\end{align}
\end{enumerate}
\end{lemma}
The proof of Lemma~\ref{lem:sharp-probabilities} is provided in Appendix~\ref{app:gram}.

We apply the second-moment method for mutual covering~\cite{liuyassaeeVerdu2019covering} to the number of pairs in~\eqref{eq:pair-count}.
{
There exist constants $C_{\pi},C_{\rm p}\in\bbR_+$ independent of $m$, the rate pair and $z^m$ such that for all sufficiently large $m$,
\begin{align}
\Pr\{T_r(z^m)=0\}
&\le \frac{\var(T_r(z^m))}{(K_1K_2p_{12})^2}\label{eq:pair-variance-step}\\
&\le \frac{1}{K_1K_2p_{12}}+\sum_{i=1}^2\frac{\bbE[\pi_i(U_{i,r}^m(1))^2]}{K_i p_{12}^2}\label{eq:shared-pair-bound}\\
&\le \frac{1}{K_1K_2p_{12}}+\frac{C_{\pi}}{K_1p_1}+\frac{C_{\pi}}{K_2p_2}\label{eq:pair-chebyshev}\\
&\le C_{\rm p}\left(\frac{m^{5/2}e^{mE_{12}}}{K_1K_2}+\frac{me^{mE_1}}{K_1}+\frac{me^{mE_2}}{K_2}\right)\label{eq:sharp-second-moment}\\
&\le C_{\rm p}(m^{-3/2}+2m^{-1})\le\frac12,\label{eq:failure-polynomial}
\end{align}
where~\eqref{eq:pair-variance-step} follows from Chebyshev's inequality since $\bbE[T_r(z^m)]=K_1K_2p_{12}$, \eqref{eq:shared-pair-bound} follows by expanding the variance of the sum in~\eqref{eq:pair-count} as detailed below, \eqref{eq:pair-chebyshev} follows since $\bbE[\pi_i(U_{i,r}^m(1))]=p_{12}$ and $\pi_i(u_i^m)\le C_{\pi}p_{12}/p_i$ by Lemma~\ref{lem:sharp-probabilities} on $\calH_i(z^m)$ and by $\pi_i(u_i^m)=0$ elsewhere, \eqref{eq:sharp-second-moment} follows from~\eqref{eq:sharp-side-prob} and~\eqref{eq:sharp-pair-prob}, and~\eqref{eq:failure-polynomial} follows from $K_i\ge m^2e^{mA_i}$ and the bounds $E_i\le A_i$ for each $i\in[2]$ and $E_{12}\le A_1+A_2$ in Lemma~\ref{lem:all-optimizers}.

In the variance expansion, each indicator has variance at most $p_{12}$, and indicators with both indices different are independent. For each $i\in[2]$, at most $K_1K_2K_{3-i}$ ordered pairs of distinct indicators share index $k_i$. Their covariance is at most the joint success probability $\bbE[\pi_i(U_{i,r}^m(1))^2]$ since the remaining codewords are independent given the common codeword, whose distribution is the same for all $k_i$. Dividing by $(K_1K_2p_{12})^2$ yields the corresponding term in~\eqref{eq:shared-pair-bound}.
}

\emph{Step 3. Covering the entire ball with one code.} As in the sphere covering argument of Dumer~\cite{dumer2007covering}, we first cover the centers of a finer covering of the sphere. Specifically, we choose a $1/\sqrt m$-net $\calT_m\subseteq\calS_m(w)$ satisfying
\begin{align}\label{eq:net-cardinality}
\max_{v^m\in\calS_m(w)}\min_{z^m\in\calT_m}\|v^m-z^m\|\le 1/\sqrt m,\qquad|\calT_m|\le(1+2m\sqrt w)^m\le (1+2m\sqrt{w_+})^m.
\end{align}
It follows from Vershynin~\cite[Corollary~4.2.13]{vershynin2018} that the unit sphere in $\bbR^m$ admits a $1/(m\sqrt w)$-net with at most $(1+2m\sqrt w)^m$ points. Scaling its points by $\sqrt{mw}$ preserves their number and yields a covering radius of at most $\sqrt{mw}/(m\sqrt w)=1/\sqrt m$. Thus,~\eqref{eq:net-cardinality} follows since $w\le w_+$.
We say that a net point $z^m\in\calT_m$ is covered if some repetition contains a pair of codewords in $\calG(z^m)$. Step~1 shows that membership in $\calG(z^m)$ suffices to satisfy the three distortion constraints for nearby lifted sequences. Under this definition, $z^m$ is uncovered if and only if $T_r(z^m)=0$ for every $r\in[N_m]$. Thus, for all sufficiently large $m$, the probability over the codebooks that some point remains uncovered satisfies
\begin{align}
\Pr\left\{\bigcup_{z^m\in\calT_m}\ \bigcap_{r\in[N_m]}\{T_r(z^m)=0\}\right\}
&\le \sum_{z^m\in\calT_m}\prod_{r\in[N_m]}\Pr\{T_r(z^m)=0\}\\
&\le(1+2m\sqrt{w_+})^m2^{-m^2}<1,\label{eq:net-union}
\end{align}
where the first inequality follows from the union bound over $\calT_m$ and independence across repetitions for each fixed $z^m$, the second follows from~\eqref{eq:failure-polynomial}, $N_m=m^2$ and~\eqref{eq:net-cardinality}, and the last follows since $m\log(1+2m\sqrt{w_+})=o(m^2)$.

Since the probability in~\eqref{eq:net-union} is strictly less than one, all net points are covered simultaneously with positive probability, i.e.,
{
\begin{align}\label{eq:net-all-covered}
\Pr\left\{\bigcap_{z^m\in\calT_m}\ \bigcup_{r\in[N_m]}\{T_r(z^m)\ge 1\}\right\}>0.
\end{align}
Fix one realization of all $N_m$ codebook pairs in~\eqref{eq:net-all-covered} and denote the resulting code by $\mathsf C$. For each $z^m\in\calT_m$, at least one repetition contains a pair in $\calG(z^m)$. The repetition index may depend on $z^m$.

Now fix any $x^n\in\calB_n$. Since $x_+^m\in\calS_m(w)$ as shown in~\eqref{eq:lift}, it follows from~\eqref{eq:net-cardinality} that there exists a point $z^m\in\calT_m$ with $\|x_+^m-z^m\|\le 1/\sqrt m$. The fixed realization in~\eqref{eq:net-all-covered} contains a pair in $\calG(z^m)$ in some repetition $r$. Applying~\eqref{eq:net-distortion-expansion} to that pair, we conclude that the corresponding triple meets all three distortion constraints. Hence, the encoder succeeds for every $x^n\in\calB_n$, i.e., $\calB_n\cap\calE_n(\mathsf C)=\varnothing$, and thus
}
\begin{align}\label{eq:ach-inclusion}
\calE_n(\mathsf C)\subseteq\calB_n^c
=\{x^n\in\bbR^n:\|x^n\|^2/n>w/s_m\}.
\end{align}

\subsubsection{Wrap Up and Second-Order Achievability}\label{sec:ach-second-order}
It follows from~\eqref{eq:repeat-overhead}, \eqref{eq:ball-error-split} and \eqref{eq:ach-inclusion} that
\begin{align}\label{eq:ach-direct-probability}
\mathrm{P}_{\mathrm{e},n}^{*}(R_1,R_2)
\le\mathrm{P}_{\mathrm{e},n}(\mathsf C)\le\Pr\{\hatS_n>w/s_m\}.
\end{align}
Using~\eqref{eq:rate-budget-selection}, \eqref{eq:scale}, $m=n+1$ and $w\le w_+$, we have that for $n\ge3$,
\begin{align}\label{eq:ach-power-offset}
u(R_1,R_2)-\frac{w}{s_m}=\frac{2h_n}{\ell}+\frac{w\xi}{m+\xi}
\le\left(\frac{16}{\ell}+w_+\xi\right)\frac{\log n}{n}.
\end{align}
Choosing $K:=16/\ell+w_+\xi$ and combining~\eqref{eq:ach-power-offset} with~\eqref{eq:ach-direct-probability}, we obtain
\begin{align}\label{eq:ach-final-epsilon}
\mathrm{P}_{\mathrm{e},n}(\mathsf C)\le\Pr\{\hatS_n>u(R_1,R_2)-K\log n/n\}.
\end{align}
The bounds in Lemmas~\ref{lem:uniform-covariance} and~\ref{lem:sharp-probabilities} hold uniformly for $R_i\le R_{\max}$, $i\in[2]$, and $u(R_1,R_2)\in\calK$. Hence, the same $K$ and lower bound on $n$ in~\eqref{eq:ach-final-epsilon} apply when the rates vary with $n$ within these restrictions.

Fix any boundary rate pair $(R_1^*,R_2^*)\in\partial\calR_{\MD}(S)$ and any $(L_1,L_2)\in\bbR^2$. For each $i\in[2]$, let $R_{i,n}:=R_i^*+L_i/\sqrt n$. We first determine how the power $u(R_{1,n},R_{2,n})$ in~\eqref{eq:merged-cutoff} varies with $(L_1,L_2)$. Recall the set $\calA$ of active individual rate constraints in~\eqref{eq:active-constraints}, the indicator $\mathsf a_\Sigma$ of an active sum rate constraint and the coefficient $\beta_\Sigma$ in~\eqref{eq:beta}. Define
\begin{align}\label{eq:cor-normal-threshold}
\tau(L_1,L_2):=\min\left(
\bigl\{\sqrt2 L_i:i\in\calA\bigr\}
\bigcup\left\{\frac{L_1+L_2}{\beta_\Sigma}:\mathsf a_\Sigma=1\right\}
\right).
\end{align}
The second set is empty if the sum rate constraint is inactive. Since $(R_1^*,R_2^*)$ is a boundary rate pair, at least one of the two sets is nonempty.

To apply the Berry--Esseen bound in~\eqref{eq:power-be} to~\eqref{eq:ach-final-epsilon}, we need the displacement of $u(R_{1,n},R_{2,n})$ from $S$ on the $1/\sqrt n$ scale, since $K\log n/n=o(1/\sqrt n)$. For the given rates, each of the three constraints in~\eqref{eq:ozarow-region} imposes an upper bound on the source variance. Inverting each constraint separately allows us to express the largest variance satisfying all three as the minimum of these upper bounds. For each $i\in[2]$, define
{
\begin{align}\label{eq:inverse-powers}
v_{i,n}:=D_i e^{2R_{i,n}}.
\end{align}
Recall that $F(\cdot)$ in~\eqref{eq:sum rate} specifies the sum rate constraint at a given source variance. Whenever $R_{1,n}+R_{2,n}$ belongs to the range of $F(\cdot)$ on $(D_{\max},\infty)$, define
\begin{align}\label{eq:inverse-sum-power}
v_{\Sigma,n}:=F^{-1}(R_{1,n}+R_{2,n}).
\end{align}
By Lemma~\ref{lem:rate-derivatives}, $F(\cdot)$ is continuous and strictly increasing on $(D_{\max},\infty)$. Since $D_{\max}<S$ and $F(w)\ge r_0(w)\to\infty$ as $w\to\infty$, the range of $F(\cdot)$ contains an open interval around $R_1^*+R_2^*\ge F(S)$. As $R_{1,n}+R_{2,n}\to R_1^*+R_2^*$, the inverse in~\eqref{eq:inverse-sum-power} exists for all sufficiently large $n$.
}
It follows from~\eqref{eq:inverse-powers} that $v_{i,n}\to D_i e^{2R_i^*}$ for each $i\in[2]$. Since $R_i^*\ge r_i(S)=\tfrac12\log(S/D_i)$, the limit equals $S$ if $i\in\calA$ and exceeds $S$ otherwise. Similarly, continuity and strict monotonicity of $F^{-1}(\cdot)$ imply that $v_{\Sigma,n}\to F^{-1}(R_1^*+R_2^*)\ge S$, with equality if and only if $R_1^*+R_2^*=F(S)$. Since $S>D_{\max}$, all three powers exceed $D_{\max}$ for sufficiently large $n$. It follows from~\eqref{eq:merged-cutoff} that
\begin{align}\label{eq:inverse-minimum}
u_n:=u(R_{1,n},R_{2,n})=\min\{v_{1,n},v_{2,n},v_{\Sigma,n}\}.
\end{align}
In particular, $u_n\to S$. Since the limiting power of each inactive constraint exceeds $S$ by a fixed positive amount, only active constraints can attain the minimum in~\eqref{eq:inverse-minimum} for all sufficiently large $n$.

For each $i\in\calA$, we have $D_i e^{2R_i^*}=S$. Expanding the exponential in~\eqref{eq:inverse-powers}, we obtain
\begin{align}\label{eq:side-fixed-power}
v_{i,n}=S e^{2L_i/\sqrt n}=S+\frac{2SL_i}{\sqrt n}+O(1/n).
\end{align}
If $\mathsf a_\Sigma=1$, it follows from~\eqref{eq:inverse-sum-power} that $F(v_{\Sigma,n})-F(S)=(L_1+L_2)/\sqrt n$. Since $F'(\cdot)$ is continuous and $F'(S)>0$, the mean value theorem implies that $v_{\Sigma,n}-S=O(1/\sqrt n)$. It follows from the local Lipschitz continuity of $F'(\cdot)$ in Lemma~\ref{lem:rate-derivatives} that the remainder in the first-order Taylor expansion of $F(\cdot)$ at $S$ is $O((v_{\Sigma,n}-S)^2)=O(1/n)$. Thus, using~\eqref{eq:beta}, we obtain
\begin{align}\label{eq:sum-fixed-power}
v_{\Sigma,n}=S+\frac{L_1+L_2}{\sqrt n F'(S)}+O(1/n)
=S+\frac{\sqrt{2}\,S}{\sqrt n}\frac{L_1+L_2}{\beta_\Sigma}+O(1/n).
\end{align}
The minimum changes by at most the largest absolute remainder in the expansions of the active constraints. Hence, even at a corner, the remainder is $O(1/n)$. Substituting~\eqref{eq:side-fixed-power} and~\eqref{eq:sum-fixed-power} for the active constraints in~\eqref{eq:inverse-minimum} and using~\eqref{eq:cor-normal-threshold}, we obtain
\begin{align}\label{eq:cutoff-offset-displacement}
u_n=S+\frac{\sqrt{2}\,S}{\sqrt n}\tau(L_1,L_2)+O(1/n).
\end{align}

It follows from~\eqref{eq:cutoff-offset-displacement} that $u_n\to S$. Since $R_{i,n}\to R_i^*$ for each $i\in[2]$, we can choose a fixed compact interval $\calK\subset(D_{\max},\infty)$ containing $u_n$ and a fixed upper bound $R_{\max}$ on both rates for all sufficiently large $n$. Thus, it follows from~\eqref{eq:ach-final-epsilon} that for all sufficiently large $n$ there exists a code $\mathsf C_n$ with $\log M_i\le nR_i^*+\sqrt n L_i$ for each $i\in[2]$ and
\begin{align}\label{eq:ach-second-tail}
\mathrm{P}_{\mathrm{e},n}^{*}(R_{1,n},R_{2,n})
\le \mathrm{P}_{\mathrm{e},n}(\mathsf C_n)
\le \Pr\{\hatS_n>u_n-K\log n/n\},
\end{align}
where $K$ is independent of $n$. The first inequality follows from~\eqref{eq:optimal-joint-error} since we can enlarge each message set to size $\lfloor e^{nR_{i,n}}\rfloor$ by leaving the additional indices unused.

Applying~\eqref{eq:power-be} with $v=u_n-K\log n/n$ to~\eqref{eq:ach-second-tail}, we obtain
\begin{align}\label{eq:ach-power-be}
\mathrm{P}_{\mathrm{e},n}(\mathsf C_n)\le\rmQ\left(\frac{\sqrt n(u_n-S)}{\sqrt{2}\,S}-\frac{K\log n}{\sqrt{2n}\,S}\right)+\frac{C_{\rm BE}}{\sqrt n}.
\end{align}
It follows from~\eqref{eq:cutoff-offset-displacement} that the argument of $\rmQ(\cdot)$ in~\eqref{eq:ach-power-be} equals $\tau(L_1,L_2)-K\log n/(\sqrt{2n}\,S)+O(1/\sqrt n)$. Since $|\rmQ'(x)|\le 1/\sqrt{2\pi}$, the mean value theorem bounds the increase in $\rmQ(\cdot)$ by $K\log n/(2\sqrt{\pi}\,S\sqrt n)+O(1/\sqrt n)$. The remainder and the Berry--Esseen term $C_{\rm BE}/\sqrt n$ together are at most $\log n/\sqrt n$ for all sufficiently large $n$. Thus, setting $C_{\rm a}:=1+K/(2\sqrt{\pi}\,S)$, it follows from~\eqref{eq:ach-second-tail}--\eqref{eq:ach-power-be} that for all sufficiently large $n$
\begin{align}\label{eq:ach-second-limit}
\mathrm{P}_{\mathrm{e},n}^{*}(R_{1,n},R_{2,n})
\le\mathrm{P}_{\mathrm{e},n}(\mathsf C_n)
\le \rmQ\bigl(\tau(L_1,L_2)\bigr)+C_{\rm a}\frac{\log n}{\sqrt n}.
\end{align}
For any $(L_1,L_2)$ satisfying~\eqref{eq:main-region-definition}, it follows from~\eqref{eq:cor-normal-threshold} that $\tau(L_1,L_2)\ge z_\varepsilon$. Taking the limit superior in~\eqref{eq:ach-second-limit}, we obtain $\limsup_{n\to\infty}\mathrm{P}_{\mathrm{e},n}(\mathsf C_n)\le \rmQ(z_\varepsilon)=\varepsilon$. Together with $\log M_i\le nR_i^*+\sqrt n L_i$ for each $i\in[2]$, the probability bound establishes the achievability part of Theorem~\ref{thm:main}.

\subsection{Converse}\label{sec:second-con}
For the converse, we upper bound the volume of the set of source sequences where all three decoders satisfy their distortion constraints. Among sets of the same volume, a ball centered at the origin has the largest Gaussian probability. This way, we lower bound the joint excess-distortion probability as desired. Fix any integers $(n,M_1,M_2)\in\bbN^3$, rate pair $(R_1,R_2)\in\bbR_{+,0}^2$ such that $u(R_1,R_2)$ in~\eqref{eq:merged-cutoff} exists and any $(n,M_1,M_2)$-code $\mathsf C$ satisfying $\log M_i\le nR_i$ for each $i\in[2]$. Define the variable
\begin{align}\label{eq:merged-vol-factor}
\gamma_n:=\frac{2e}{n}\Gamma(1+n/2)^{2/n}.
\end{align}
Recalling the empirical power $\hatS_n$ in~\eqref{eq:random-empirical-power}, we show that
\begin{align}\label{eq:volume-tail}
\mathrm{P}_{\mathrm{e},n}(\mathsf C)\ge\Pr\{\hatS_n>\gamma_n u(R_1,R_2)\}.
\end{align}

Since~\eqref{eq:volume-tail} holds trivially when $\mathrm{P}_{\mathrm{e},n}(\mathsf C)=1$, assume that $\mathrm{P}_{\mathrm{e},n}(\mathsf C)<1$. Let $\calD:=\calE_n(\mathsf C)^c$ denote the set of source sequences for which all three distortion constraints are satisfied. To apply the entropy-power bounds below to a source uniformly distributed over $\calD$, we first verify that $0<\operatorname{vol}_n(\calD)<\infty$. Since $X^n$ has a density and $\Pr\{X^n\in\calD\}=1-\mathrm{P}_{\mathrm{e},n}(\mathsf C)>0$, the set $\calD$ has positive volume. Furthermore, for each $x^n\in\calD$ with $(j_1,j_2)=f(x^n)$, the first side distortion constraint implies that $\|x^n-\phi_1(j_1)\|^2\le nD_1$. Thus, $\calD$ lies in the union of at most $M_1$ balls of radius $\sqrt{nD_1}$ and has finite volume. We can therefore define $\tildeX^n$ with density $1/\operatorname{vol}_n(\calD)$ on $\calD$ and zero elsewhere. Its differential entropy $h(\tildeX^n)=\log\operatorname{vol}_n(\calD)$ is finite. Since every $x^n\in\calD$ satisfies all three distortion constraints, the same constraints hold in expectation under the uniform distribution. Thus, to upper bound $\operatorname{vol}_n(\calD)$, it suffices to upper bound the entropy power of a source satisfying the expected distortion constraints.

We use the entropy-power method of Ozarow and Zamir~\cite{ozarow1980,zamir1999,kochmanordentlichpolyanskiy2018}. Let $\barX^n$ be any absolutely continuous random vector with finite differential entropy and let $a:=N(\barX^n)$ denote its entropy power. Given the input $\barX^n$, denote the two messages by $\barJ:=(\barJ_1,\barJ_2)=f(\barX^n)$ and the three reconstructions by $\hatbarX_j^n$, $j\in[0:2]$. We first show that if $\bbE[\|\barX^n-\hatbarX_j^n\|^2]/n\le D_j$ for all $j\in[0:2]$, then
\begin{align}\label{eq:epi-side}
\log M_i\ge\frac n2\log\frac{a}{D_i},\qquad i\in[2],
\end{align}
and for any $t\in\bbR_+$,
\begin{align}\label{eq:epi-sum}
\log M_1+\log M_2\ge\frac n2\log\frac{a(a+t)(D_0+t)}{D_0(D_1+t)(D_2+t)}=n\phi(a,t).
\end{align}
For $a>D_{\max}$, taking the supremum over $t>0$ in~\eqref{eq:epi-sum} yields $\log M_1+\log M_2\ge nF(a)$ by continuity at $t=0$ and $t=\infty$.

Since the decoders have finitely many reconstruction vectors and the reconstruction errors have finite second moments, $\barX^n$ has a finite second moment. Recall that for any random vector $T^n$ with density $p(\cdot)$ and finite second moment per symbol $\sigma^2:=\bbE[\|T^n\|^2]/n\in\bbR_+$, we can bound its entropy using the $\calN(\bzero_n,\sigma^2 \bI_n)$ density $g(\cdot)$. Since $D(p\|g)=-h(T^n)-\bbE[\log g(T^n)]\ge 0$, we have
\begin{align}\label{eq:epi-moment}
h(T^n)\le-\bbE[\log g(T^n)]=\frac n2\log(2\pi e\sigma^2),
\end{align}
where the equality follows by substituting $-\log g(T^n)=\frac n2\log(2\pi\sigma^2)+\|T^n\|^2/(2\sigma^2)$ and taking expectations. In particular, since $\bbE[\|T^n\|^2]=n\sigma^2$, the expectation of the second term is $n/2$. Hence, the bound in~\eqref{eq:epi-moment} holds even if $T^n$ has nonzero mean. For each side decoder $i\in[2]$, we have
\begin{align}
\log M_i&\ge H(\barJ_i)=I(\barX^n;\barJ_i)=h(\barX^n)-h(\barX^n\mid \barJ_i)\label{eq:epi-index}\\
&=h(\barX^n)-h(\barX^n-\hatbarX_i^n\mid \barJ_i)\ge h(\barX^n)-h(\barX^n-\hatbarX_i^n)\label{eq:epi-translate}\\
&\ge h(\barX^n)-\frac n2\log(2\pi eD_i)=\frac n2\log\frac{a}{D_i},
\end{align}
where~\eqref{eq:epi-index} follows since $\barJ_i$ is a deterministic function of $\barX^n$ taking at most $M_i$ values, \eqref{eq:epi-translate} follows since $\barJ_i$ determines $\hatbarX_i^n$ and conditioning reduces entropy, and the last inequality follows from~\eqref{eq:epi-moment} and the $i$-th distortion constraint.

To prove~\eqref{eq:epi-sum}, fix any $t\in\bbR_+$, let $Z^n\sim\calN(\bzero_n,t\bI_n)$ be independent of $(\barX^n,\barJ_1,\barJ_2)$ and define $Y^n:=\barX^n+Z^n$. Expanding $H(\barJ_i)=I(Y^n;\barJ_i)+H(\barJ_i\mid Y^n)$ for each $i\in[2]$ and using $H(\barJ\mid Y^n)=I(\barX^n;\barJ\mid Y^n)$, we obtain
\begin{align}\label{eq:epi-info-identity}
H(\barJ_1)+H(\barJ_2)=I(\barX^n;\barJ\mid Y^n)+I(Y^n;\barJ_1)+I(Y^n;\barJ_2)+I(\barJ_1;\barJ_2\mid Y^n).
\end{align}

Note that $Y^n$ has a bounded density and a finite second moment by the independence and Gaussianity of $Z^n$. Thus, $h(Y^n)$ is finite. Since the transformation $(\barX^n,Z^n)\mapsto(\barX^n,Y^n)$ has unit Jacobian, $h(\barX^n\mid Y^n)=h(\barX^n)+h(Z^n)-h(Y^n)$ is also finite. Conditioning further on the messages reduces either entropy by at most $H(\barJ)$. Using $\log M_i\ge H(\barJ_i)$ and dropping the nonnegative term $I(\barJ_1;\barJ_2\mid Y^n)$ in~\eqref{eq:epi-info-identity}, we obtain
\begin{align}
\log M_1+\log M_2
&\ge h(\barX^n\mid Y^n)-h(\barX^n\mid \barJ,Y^n)+2h(Y^n)-\sum_{i\in[2]}h(Y^n\mid \barJ_i)\\
&=h(\barX^n)+h(Z^n)+h(Y^n)-h(\barX^n\mid \barJ,Y^n)-\sum_{i\in[2]}h(Y^n\mid \barJ_i).\label{eq:epi-sum-chain}
\end{align}
For each $i\in[2]$, we have $Y^n-\hatbarX_i^n=(\barX^n-\hatbarX_i^n)+Z^n$. Since the two summands are independent and the noise has zero mean, the second moment per symbol of their sum is at most $D_i+t$. Thus, applying~\eqref{eq:epi-moment}, we obtain
\begin{align}\label{eq:epi-side-conditional}
h(Y^n\mid \barJ_i)=h(Y^n-\hatbarX_i^n\mid \barJ_i)\le h(Y^n-\hatbarX_i^n)
\le\frac n2\log\bigl(2\pi e(D_i+t)\bigr).
\end{align}
For the central decoder, define $E^n:=\barX^n-\hatbarX_0^n$ and $B^n:=Y^n-\hatbarX_0^n=E^n+Z^n$. For any $\theta\in\bbR$, we have
\begin{align}
h(\barX^n\mid \barJ,Y^n)&=h(E^n\mid \barJ,B^n)=h(E^n-\theta B^n\mid \barJ,B^n)\label{eq:epi-central-shift}\\
&\le h\bigl((1-\theta)E^n-\theta Z^n\bigr)
\le\frac n2\log\Bigl(2\pi e\bigl((1-\theta)^2D_0+\theta^2t\bigr)\Bigr),
\end{align}
where~\eqref{eq:epi-central-shift} follows since $\barJ$ determines the central reconstruction and translations by functions of the conditioning variables preserve conditional entropy. The first inequality follows since conditioning reduces entropy and the second follows from~\eqref{eq:epi-moment}, the independence of $Z^n$ and $E^n$ and the central distortion constraint. Choosing $\theta=D_0/(D_0+t)$ to minimize the quadratic expression, we obtain
\begin{align}\label{eq:epi-central-result}
h(\barX^n\mid \barJ,Y^n)\le\frac n2\log\left(2\pi e\frac{D_0t}{D_0+t}\right).
\end{align}

Finally, since $\barX^n$ and $Z^n$ are independent and have densities, the vector entropy-power inequality~\cite[Theorem~17.7.3, (17.86)]{coverthomas2006} implies $N(Y^n)\ge N(\barX^n)+N(Z^n)=a+t$. Thus,
\begin{align}\label{eq:epi-convolution}
h(Y^n)\ge\frac n2\log\bigl(2\pi e(a+t)\bigr).
\end{align}
It follows from the definitions of $a$ and $Z^n$ that
\begin{align}\label{eq:epi-h-source}
h(\barX^n)=\frac n2\log(2\pi ea)
\end{align}
and
\begin{align}\label{eq:epi-h-noise}
h(Z^n)=\frac n2\log(2\pi et).
\end{align}
Substituting~\eqref{eq:epi-side-conditional}, \eqref{eq:epi-central-result} and~\eqref{eq:epi-convolution}--\eqref{eq:epi-h-noise} into~\eqref{eq:epi-sum-chain} and cancelling the common factors of $2\pi e$ and $t$, we obtain~\eqref{eq:epi-sum}.

To bound the volume of $\calD$, we now apply the entropy-power bounds in~\eqref{eq:epi-side} and~\eqref{eq:epi-sum} to the uniform distribution on $\calD$. Since $h(\tildeX^n)=\log\operatorname{vol}_n(\calD)$, its entropy power is $a=\operatorname{vol}_n(\calD)^{2/n}/(2\pi e)$. We claim that $a\le u(R_1,R_2)$. If $a\le D_{\max}$, the claim follows from $u(R_1,R_2)>D_{\max}$. Otherwise, dividing the two bounds by $n$ and taking the supremum over $t>0$ in the sum rate bound, we obtain $r_i(a)\le R_i$ for each $i\in[2]$ and $F(a)\le R_1+R_2$. Thus, $a\in\calW(R_1,R_2)$ and it follows from~\eqref{eq:merged-cutoff} that $a\le u(R_1,R_2)$.

Let $\tildeB_n$ be the ball centered at the origin with volume $\operatorname{vol}_n(\calD)$ and denote its radius by $\rho$. Using the volume formula for an $n$-dimensional ball, we have
\begin{align}
\frac{\pi^{n/2}\rho^n}{\Gamma(1+n/2)}=\operatorname{vol}_n(\calD)=(2\pi e a)^{n/2}.
\end{align}
Solving for the squared radius per symbol and recalling~\eqref{eq:merged-vol-factor}, we obtain
\begin{align}\label{eq:volume-radius}
\frac{\rho^2}{n}=\frac{2e}{n}\Gamma(1+n/2)^{2/n}a=\gamma_n a\le\gamma_n u(R_1,R_2).
\end{align}
To compare the Gaussian probabilities of the two sets, let $g_S$ denote the density of $X^n$ and let $b$ be its value at radius $\rho$. Since $g_S$ is radially decreasing, we have $g_S\ge b$ on $\tildeB_n$ and $g_S\le b$ outside. Thus,
\begin{align}
\Pr\{X^n\in\tildeB_n\}-\Pr\{X^n\in\calD\}
&=\int_{\tildeB_n\setminus\calD}g_S(x^n)\,\mathrm{d}x^n
-\int_{\calD\setminus\tildeB_n}g_S(x^n)\,\mathrm{d}x^n\\
&\ge b\bigl(\operatorname{vol}_n(\tildeB_n\setminus\calD)-\operatorname{vol}_n(\calD\setminus\tildeB_n)\bigr)=0,
\end{align}
where the last equality follows since the two sets have the same volume. Taking complements and using~\eqref{eq:volume-radius}, we obtain
\begin{align}
\mathrm{P}_{\mathrm{e},n}(\mathsf C)=1-\Pr\{X^n\in\calD\}
\ge\Pr\{\hatS_n>\rho^2/n\}\ge\Pr\{\hatS_n>\gamma_n u(R_1,R_2)\}.
\end{align}
The last inequality establishes~\eqref{eq:volume-tail}. We next evaluate the resulting lower bound when the rates approach a boundary rate pair at order $1/\sqrt n$.

Fix any $(R_1^*,R_2^*)\in\partial\calR_{\MD}(S)$ and $(L_1,L_2)\in\bbR^2$. Recall that $R_{i,n}=R_i^*+L_i/\sqrt n$ for each $i\in[2]$ and $u_n=u(R_{1,n},R_{2,n})$ with $u(\cdot,\cdot)$ defined in~\eqref{eq:merged-cutoff}. Since~\eqref{eq:volume-tail} holds for every code with $\log M_i\le nR_{i,n}$ for each $i\in[2]$, for all sufficiently large $n$ we obtain from~\eqref{eq:optimal-joint-error} that
\begin{align}\label{eq:con-second-tail}
\mathrm{P}_{\mathrm{e},n}^{*}(R_{1,n},R_{2,n})\ge\Pr\{\hatS_n>\gamma_n u_n\}.
\end{align}
To quantify the effect of the volume bound, we apply Stirling's formula~\cite[Eq.~(5.11.1)]{dlmf16} to~\eqref{eq:merged-vol-factor}. Since $\log\Gamma(1+n/2)=\frac n2\log(n/(2e))+\frac12\log(\pi n)+O(1/n)$, we obtain
\begin{align}\label{eq:volume-expansion}
\gamma_n=\exp\left\{\frac{\log(\pi n)}{n}+O\left(\frac{1}{n^2}\right)\right\}
=1+\frac{\log(\pi n)}{n}+O\left(\frac{\log^2 n}{n^2}\right).
\end{align}
Since $u_n\to S$, the difference $(\gamma_n-1)u_n=O(\log n/n)$ is of smaller order than the standard deviation $\sqrt{2}\,S/\sqrt n$ of $\hatS_n$. Normalizing the threshold as in~\eqref{eq:power-be} and using~\eqref{eq:cutoff-offset-displacement} and~\eqref{eq:volume-expansion}, we obtain
\begin{align}\label{eq:con-second-threshold}
\frac{\sqrt n(\gamma_n u_n-S)}{\sqrt{2}\,S}
=\tau(L_1,L_2)+\frac{\log(\pi n)}{\sqrt{2n}}+O\left(\frac{1}{\sqrt n}\right).
\end{align}
Applying~\eqref{eq:power-be} with $v=\gamma_n u_n$ to~\eqref{eq:con-second-tail}, we obtain
\begin{align}\label{eq:con-power-be}
\mathrm{P}_{\mathrm{e},n}^{*}(R_{1,n},R_{2,n})\ge\rmQ\left(\frac{\sqrt n(\gamma_n u_n-S)}{\sqrt{2}\,S}\right)-\frac{C_{\rm BE}}{\sqrt n}.
\end{align}
Using~\eqref{eq:con-second-threshold}, \eqref{eq:con-power-be} and $|\rmQ'(x)|\le 1/\sqrt{2\pi}$, we obtain, for some constant $C_{\rm c}\in\bbR_+$ and all sufficiently large $n$,
\begin{align}\label{eq:con-second-limit}
\mathrm{P}_{\mathrm{e},n}^{*}(R_{1,n},R_{2,n})\ge\rmQ\bigl(\tau(L_1,L_2)\bigr)-C_{\rm c}\frac{\log n}{\sqrt n}.
\end{align}
Combining~\eqref{eq:ach-second-limit} and~\eqref{eq:con-second-limit}, we obtain, for every fixed boundary rate pair $(R_1^*,R_2^*)$ and fixed $(L_1,L_2)\in\bbR^2$,
\begin{align}\label{eq:cor-optimal-error}
\mathrm{P}_{\mathrm{e},n}^{*}\left(R_1^*+\frac{L_1}{\sqrt n},R_2^*+\frac{L_2}{\sqrt n}\right)
=\rmQ\bigl(\tau(L_1,L_2)\bigr)+O\left(\frac{\log n}{\sqrt n}\right).
\end{align}

Now let $(L_1,L_2)$ be any second-order $(R_1^*,R_2^*,\varepsilon)$-achievable rate pair. Fix a sequence of codes satisfying~\eqref{eq:second-order-definition} and~\eqref{eq:second-order-reliability}. For any $h\in\bbR_+$, it follows from~\eqref{eq:second-order-definition} that $\log M_i\le nR_i^*+\sqrt n(L_i+h)$ for both $i\in[2]$ and all sufficiently large $n$. Each such code is therefore admissible at rates $R_i^*+(L_i+h)/\sqrt n$, $i\in[2]$, and its joint excess-distortion probability is at least the optimum at those rates. Thus, applying~\eqref{eq:con-second-limit} to $(L_1+h,L_2+h)$ and taking the limit inferior in $n$, we obtain
\begin{align}
\rmQ\bigl(\tau(L_1+h,L_2+h)\bigr)
\le\liminf_{n\to\infty}\mathrm{P}_{\mathrm{e},n}(\mathsf C)
\le\limsup_{n\to\infty}\mathrm{P}_{\mathrm{e},n}(\mathsf C)\le\varepsilon.
\end{align}
Letting $h\downarrow0$ and using the continuity of $\tau(\cdot,\cdot)$ as a finite minimum of linear functions and the continuity and strict decrease of $\rmQ(\cdot)$, we obtain $\tau(L_1,L_2)\ge z_\varepsilon$, which is equivalent to the constraints in~\eqref{eq:main-region-definition}. Since the right hand side of~\eqref{eq:main-region-definition} is an intersection of closed half-spaces, these constraints also hold for the convex closure in Definition~\ref{def:second-order}.

It remains to specialize~\eqref{eq:main-region-definition} to each boundary rate pair. In Fig.~\ref{fig:md-boundary}(a), the first individual rate constraint is active in cases~(i) and~(ii), the second in cases~(iv) and~(v), and the sum rate constraint in cases~(ii)--(iv). Substituting these constraints into~\eqref{eq:main-region-definition}, we obtain~\eqref{eq:five-cases}. The same argument applies to the two open rays in Fig.~\ref{fig:md-boundary}(b). At $C$, both individual rate constraints are active and $t^*(S)=0$ by Lemma~\ref{lem:ozarow-regimes}. Thus, it follows from~\eqref{eq:beta} that $\beta_\Sigma z_\varepsilon=\sqrt2\,z_\varepsilon$. Adding the two inequalities $L_i\ge z_\varepsilon/\sqrt2$, $i\in[2]$, we obtain the sum rate constraint for every $\varepsilon\in(0,1)$. The redundancy of the sum rate constraint proves~\eqref{eq:collapsed-corner} and completes the proof of Theorem~\ref{thm:main}.

\section{Conclusion}\label{sec:discussion}
We derived the exact second-order coding region for Gaussian multiple descriptions under a joint excess-distortion probability constraint. In particular, we showed that the dispersion of each active individual rate constraint equals the point-to-point Gaussian dispersion of $1/2$. The sum rate dispersion equals $1/2$ in the central rate dominated regime, lies strictly between $1/2$ and $2$ in the strictly coupled regime and equals $2$ in the individual rate dominated regime. The distinction between the regimes is particularly evident at a corner. When only one individual rate constraint and the sum rate constraint are active, increasing the corresponding second-order rate by a given amount reduces the minimum achievable second-order rate of the other message by the same amount. When both individual rate constraints are active, their sum already implies the second-order sum rate constraint. Hence, increasing either second-order rate cannot reduce the minimum required rate of the other message.

We next discuss future directions. Firstly, a natural continuation of our second-order analysis is to characterize the third-order term in the coding rates. Such a refinement could improve the approximation at short blocklengths, potentially using ideas from~\cite{tan2026thirdlossy}. Secondly, we characterized the coding rates as the blocklength increases. In practice, one might also be interested in the reverse problem. Given a prescribed rate pair and a target joint excess-distortion probability, what is the minimum required blocklength? To answer this question, the sample complexity analyses in~\cite{viaud2026channel,viaud2026lossless} would be helpful. Finally, we only studied Gaussian sources in this paper. Discrete sources under bounded distortion measures are also of great interest. It would be good to derive tight second-order asymptotics for multiple descriptions of discrete sources. To do so, one can start with special cases for which the first-order rate region is known. In other cases, one may first need to characterize the first-order rate region.

\section*{Acknowledgment}
The author used ChatGPT (OpenAI 6.2 Astra and 6.3 Astra) to test proof strategies and expand intermediate derivations in Section~\ref{sec:proof-main} and Appendices~A--D, generate numerical examples in Section~\ref{sec:example} and Appendix~\ref{app:examples}, and revise the mathematical writing throughout the manuscript. The author independently verified each step and takes full responsibility for the mathematical results and the manuscript.

\appendices

\section{Equivalence of the Two First-Order Distortion Criteria}\label{app:first-order-equivalence}

We show that the rate-distortion region in Definition~\ref{def:first-order} coincides with that derived by Ozarow~\cite[Theorem~1]{ozarow1980} under expected quadratic distortion constraints. For achievability, fix any rate pair $(R_1,R_2)$ satisfying the three inequalities in~\eqref{eq:ozarow-region} strictly. It follows from the continuity of $r_1(\cdot)$, $r_2(\cdot)$ and $F(\cdot)$ that these rates are feasible at some power larger than $S$ and thus $u(R_1,R_2)>S$ in~\eqref{eq:merged-cutoff}. For each sufficiently large $n$, the code in Section~\ref{sec:cover} satisfies $\log M_i\le nR_i$ for each $i\in[2]$. It follows from~\eqref{eq:ach-direct-probability} and~\eqref{eq:ach-power-offset} that for some constant $K\in\bbR_+$
\begin{align}
\mathrm{P}_{\mathrm{e},n}(\mathsf C)
\le\Pr\left\{\hatS_n>u(R_1,R_2)-K\frac{\log n}{n}\right\}\to0,
\end{align}
where the threshold converges to $u(R_1,R_2)>S$. It follows from~\eqref{eq:empirical-power-mean} and~\eqref{eq:empirical-power-moments} that $\hatS_n$ converges in probability to $S$, which establishes the asserted convergence. For any boundary rate pair, increasing both rates by an arbitrarily small positive constant makes all three inequalities strict. Taking the closure establishes achievability.

Conversely, since the quadratic distortion is unbounded, a vanishing joint excess-distortion probability alone does not control the expected distortion on the error event. To bound the expected distortion on the error event without increasing the rates, fix a sequence of codes satisfying~\eqref{eq:first-order-achievable} and~\eqref{eq:first-order-error}. Fix $W>S$. Given $y^n\in\bbR^n$, define the Euclidean projection onto the closed ball of radius $\sqrt{nW}$ centered at the origin by
\begin{align}\label{eq:app-ball-projection}
\Pi_{n,W}(y^n):=\begin{cases}
y^n, & \|y^n\|\le\sqrt{nW},\\[2mm]
\displaystyle\frac{\sqrt{nW}}{\|y^n\|}y^n, & \|y^n\|>\sqrt{nW}.
\end{cases}
\end{align}
For each $j\in[0:2]$, replace the reconstruction $\hatX_j^n$ by $\hatX_{j,\mathrm{proj}}^n:=\Pi_{n,W}(\hatX_j^n)$. The encoder and the message sizes remain unchanged. Recall the joint excess-distortion set $\calE_n(\mathsf C)$ of the original code and define the event
\begin{align}
\calF_n:=\{X^n\in\calE_n(\mathsf C)\}\cup\{\hatS_n>W\}.
\end{align}
On $\calF_n^c$, $X^n$ lies in the ball and the original code satisfies all three distortion constraints. Since projection onto the ball cannot increase the distance to any point in the ball, the projected code also satisfies all three constraints on $\calF_n^c$. On $\calF_n$, for each $j\in[0:2]$, we have
\begin{align}
\frac1n\|X^n-\hatX_{j,\mathrm{proj}}^n\|^2
&\le \frac2n\|X^n\|^2+\frac2n\|\hatX_{j,\mathrm{proj}}^n\|^2\\
&\le 2(\hatS_n+W),\label{eq:app-projected-distortion}
\end{align}
where the first inequality follows from the triangle inequality and $(a+b)^2\le 2(a^2+b^2)$, and the second follows from $\hatS_n=\|X^n\|^2/n$ and the bound $\|\hatX_{j,\mathrm{proj}}^n\|^2\le nW$. The latter bound follows from~\eqref{eq:app-ball-projection}. Thus, for each $j\in[0:2]$, we have
\begin{align}
\frac1n\bbE\bigl[\|X^n-\hatX_{j,\mathrm{proj}}^n\|^2\bigr]
&\le D_j+2\bbE\bigl[(\hatS_n+W)\bone\{\calF_n\}\bigr]\\
&\le D_j+2\sqrt{\bbE\bigl[(\hatS_n+W)^2\bigr]\Pr\{\calF_n\}}\\
&\le D_j+2\sqrt{\bigl((S+W)^2+2S^2/n\bigr)
\bigl(\mathrm{P}_{\mathrm{e},n}(\mathsf C)+\Pr\{\hatS_n>W\}\bigr)}
=D_j+o(1),
\end{align}
where the first inequality follows by splitting the expectation over $\calF_n^c$ and $\calF_n$ and using~\eqref{eq:app-projected-distortion} on $\calF_n$. The second follows from the Cauchy--Schwarz inequality. For the third inequality, we apply the union bound to $\calF_n$ and use the identity $\bbE[(\hatS_n+W)^2]=(S+W)^2+2S^2/n$, which follows from~\eqref{eq:empirical-power-mean} and~\eqref{eq:empirical-power-moments}. It follows from~\eqref{eq:first-order-error} that the first probability tends to zero. Since $W>S$, the second tends to zero by the law of large numbers.

Fix any $t\in\bbR_+$ and $0<\eta<S-D_{\max}$. For all sufficiently large $n$, we can apply~\eqref{eq:epi-side} and~\eqref{eq:epi-sum} to the projected code with $\barX^n=X^n$, $a=N(X^n)=S$ and $D_j$ replaced by $D_j+\eta$ for each $j\in[0:2]$. Dividing both bounds by $n$, taking the limit superior in $n$ using~\eqref{eq:first-order-achievable} and subsequently letting $\eta\downarrow0$, we obtain $R_i\ge r_i(S)$ for each $i\in[2]$ and $R_1+R_2\ge\phi(S,t)$. Since $\phi(S,t)$ is continuous at both endpoints, we have $R_1+R_2\ge\sup_{t\in\bbR_+}\phi(S,t)=F(S)$. The three inequalities are preserved under closure, which establishes~\eqref{eq:ozarow-region}.

\section{Proofs of Lemmas~\ref{lem:ozarow-regimes} and~\ref{lem:rate-derivatives}}\label{app:regimes}

Fix any $w>D_{\max}$. We first determine the maximizer $t^*(w)$ in~\eqref{eq:sum rate} and then analyze $F'(\cdot)$ at and away from the two transitions. Recall the definitions of $\Delta_\infty(w)$ and $\Delta_0(w)$ in~\eqref{eq:branch-conditions} and~\eqref{eq:branch-zero}, respectively. Multiplying $2\partial_t\phi(w,t)$ in~\eqref{eq:phi-shape-derivative} by the positive product $(w+t)(D_0+t)(D_1+t)(D_2+t)$, we obtain the polynomial
\begin{align}\label{eq:phi-polynomial}
\mathsf P_w(t):=\Delta_\infty(w)t^2+2(D_1D_2-wD_0)t+wD_0D_1D_2\Delta_0(w).
\end{align}
Since $\partial_t\phi(w,t)$ has the same sign as $\mathsf P_w(t)$, we can locate the maximizer by examining the coefficients in~\eqref{eq:phi-polynomial}. Firstly, suppose that $\Delta_\infty(w)\ge0$. Since $(w-D_1)(w-D_2)>0$, we have $D_1D_2>w(D_1+D_2-w)\ge wD_0$. Thus, the coefficient of $t$ in~\eqref{eq:phi-polynomial} is positive. Furthermore,
\begin{align}
\Delta_0(w)>\frac{w}{D_1D_2}+\frac1w-\frac1{D_1}-\frac1{D_2}
=\frac{(w-D_1)(w-D_2)}{wD_1D_2}>0.
\end{align}
It follows that $\mathsf P_w(t)>0$ for all finite $t\in\bbR_{+,0}$ and thus $t^*(w)=\infty$.

Secondly, suppose that $\Delta_0(w)\le0$. The preceding argument implies that $\Delta_\infty(w)<0$. Solving $\Delta_0(w)\le0$ for $D_0$, we obtain
\begin{align}
wD_0\ge\frac{w^2D_1D_2}{w(D_1+D_2)-D_1D_2}>D_1D_2,
\end{align}
where the denominator equals $wD_1+D_2(w-D_1)>0$ and is strictly smaller than $w^2$ since $(w-D_1)(w-D_2)>0$. Thus, $\mathsf P_w(t)<0$ for all $t\in\bbR_+$, including when $\mathsf P_w(0)=0$, and $t^*(w)=0$. Finally, suppose that $\Delta_\infty(w)<0<\Delta_0(w)$. Thus, the leading and constant coefficients of $\mathsf P_w$ have opposite signs. Hence, the two roots are real and have opposite signs. As $t$ increases from zero, $\partial_t\phi(w,t)$ changes sign from positive to negative at the unique positive root $t^*(w)$. Since $\phi(w,0)=r_1(w)+r_2(w)$ and $\phi(w,\infty)=r_0(w)$, the maximum strictly exceeds both endpoint values in the strictly coupled regime. Taking $w=S$ completes the proof of Lemma~\ref{lem:ozarow-regimes}.

We next prove Lemma~\ref{lem:rate-derivatives}. We first express the maximization over a compact interval by setting $s=(1+t)^{-1}$, with $s=0$ for $t=\infty$. Define $\widetilde\phi(w,s):=\phi(w,(1-s)/s)$ for $s\in(0,1]$, $\widetilde\phi(w,0):=r_0(w)$ and $s^*(w):=(1+t^*(w))^{-1}$. Substituting $t=(1-s)/s$ and canceling the common factors of $s$ yields
\begin{align}
\widetilde\phi(w,s)=\frac12\log\frac{w(ws+1-s)(D_0s+1-s)}{D_0(D_1s+1-s)(D_2s+1-s)}.
\end{align}
At $s=0$, the right-hand side equals $r_0(w)$. Since all factors inside the logarithm are positive for $s\in[0,1]$, both $\widetilde\phi(\cdot,\cdot)$ and its partial derivative in $w$ are continuous on $\calK\times[0,1]$ for any compact interval $\calK\subset(D_{\max},\infty)$. In particular,
\begin{align}\label{eq:compactified-derivative}
\partial_w\widetilde\phi(w,s)=\frac12\left(\frac1w+\frac{s}{ws+1-s}\right).
\end{align}
We first verify the continuity of the maximizer. Let $w_k\to w$ and choose any convergent subsequence of $s^*(w_k)$ with limit $s_0$. For each $s\in[0,1]$, taking limits along the subsequence in $\widetilde\phi(w_k,s^*(w_k))\ge\widetilde\phi(w_k,s)$ yields $\widetilde\phi(w,s_0)\ge\widetilde\phi(w,s)$. By uniqueness, $s_0=s^*(w)$. Since $[0,1]$ is compact, the entire sequence converges to $s^*(w)$.

For $h>0$, we lower bound $F(w+h)$ by evaluating $\widetilde\phi(w+h,\cdot)$ at $s^*(w)$ and lower bound $F(w)$ by evaluating $\widetilde\phi(w,\cdot)$ at $s^*(w+h)$. Subtracting and dividing by $h$, we obtain
\begin{align}
\frac{\widetilde\phi(w+h,s^*(w))-\widetilde\phi(w,s^*(w))}{h}
&\le\frac{F(w+h)-F(w)}h\\
&\le\frac{\widetilde\phi(w+h,s^*(w+h))-\widetilde\phi(w,s^*(w+h))}{h}.
\end{align}
It follows from the mean value theorem, continuity of $s^*(\cdot)$ and~\eqref{eq:compactified-derivative} that both bounds converge to $\partial_w\widetilde\phi(w,s^*(w))$ as $h\downarrow0$. For $h<0$, both inequalities reverse and the two bounds converge to the same limit as $h\uparrow0$. Thus, $F(\cdot)$ is continuously differentiable with derivative in~\eqref{eq:F-general-derivative}. Since $\widetilde\phi(\cdot,\cdot)$ is jointly continuous in $(w,D_0,D_1,D_2,s)$ whenever~\eqref{eq:distortion-assumptions} holds with $S$ replaced by $w$, the same argument establishes continuity of $s^*(\cdot)$ in all four parameters. It thus follows from~\eqref{eq:compactified-derivative} and~\eqref{eq:beta} that the sum rate dispersion is continuous in the distortion levels, as illustrated in Fig.~\ref{fig:dispersion-regimes}.

It remains to show that $F'(\cdot)$ is locally Lipschitz. Denote the coefficients of $t^2$, $t$ and $1$ in~\eqref{eq:phi-polynomial} by $A_w$, $B_w$ and $C_w$, respectively. In the strictly coupled regime, $A_w<0<C_w$ and the positive root is
\begin{align}
t^*(w)=\frac{-B_w-\sqrt{B_w^2-4A_wC_w}}{2A_w}
=\frac{2C_w}{\sqrt{B_w^2-4A_wC_w}-B_w}.
\end{align}
Thus, $F'(\cdot)$ is smooth in the interior of each regime. At the transition $A_w=0$, we have $B_w=2(w-D_1)(w-D_2)>0$. The reciprocal $y=1/t^*(w)$ on the strictly coupled side satisfies $C_wy^2+B_wy+A_w=0$ and tends to zero by continuity of $s^*(\cdot)$. Since the root $y=0$ at the transition is simple, the implicit function theorem ensures a smooth extension with bounded derivative in a neighborhood of the transition. On the other side $y=0$. Hence, $(w+t^*(w))^{-1}=y/(1+wy)$ is continuous with bounded one-sided derivatives near the transition and is thus locally Lipschitz. At the transition $C_w=0$, we have $B_w<0$ by the second case above. The root $t=0$ is again simple, so the smooth extension of $t^*(w)$ from the strictly coupled side meets the constant zero on the other side with bounded one-sided derivatives. Thus, it follows from~\eqref{eq:F-general-derivative} that for either transition point $w_0$, there exists a constant $C\in\bbR_+$ that bounds the absolute value of $F''(\cdot)$ on both sides of $w_0$ in a punctured neighborhood of $w_0$. For $w_1<w_0<w_2$ in that neighborhood, continuity of $F'(\cdot)$ at $w_0$ and the mean value theorem on each side yield
\begin{align}
|F'(w_2)-F'(w_1)|&\le |F'(w_2)-F'(w_0)|+|F'(w_0)-F'(w_1)|\\
&\le C(w_2-w_0)+C(w_0-w_1)=C(w_2-w_1).
\end{align}
When $w_1$ and $w_2$ lie on the same side of $w_0$, the same bound follows directly from the mean value theorem. Hence, $F'(\cdot)$ is locally Lipschitz continuous throughout its domain.

\section{Proofs of Lemmas~\ref{lem:all-optimizers} and~\ref{lem:uniform-covariance}}\label{app:channels}

\emph{Proof of Lemma~\ref{lem:all-optimizers}.} Recall $w$ in~\eqref{eq:rate-budget-selection} and the bounds $A_i\ge r_i(w)$ and $A_1+A_2\ge F(w)$ in~\eqref{eq:budget-firstorder-feasible} and~\eqref{eq:budget-sum-feasible}, respectively. Let $\bSigma_W$ denote the covariance matrix of $(W_1,W_2)^{\mathsf T}$ with diagonal entries $a_1,a_2$ in~\eqref{eq:design-variances} and off-diagonal entry $c_W$. We verified that $\Delta=\det\bSigma_W>0$ before~\eqref{eq:target-entries}. Recall that $U_i=X^{(w)}+W_i$ and $b_i=w+a_i$ for each $i\in[2]$, where $X^{(w)}\sim\calN(0,w)$ is independent of $(W_1,W_2)$. It follows from Gaussian conditioning that $\sigma_i^2=w-w^2/b_i$ for each $i\in[2]$. To evaluate $\sigma_0^2$, let $\mathbf e=(1,1)^{\mathsf T}$ and fix the observation vector $\bu=(u_1,u_2)^{\mathsf T}$. The conditional density of $X^{(w)}$ at $x$ given $\bu$ is proportional to
\begin{align}
\exp\left\{-\frac12\left(\frac{x^2}{w}+(\bu-x\mathbf e)^{\mathsf T}\bSigma_W^{-1}(\bu-x\mathbf e)\right)\right\}.
\end{align}
Identifying the coefficient of $x^2$ inside the parentheses and inverting $\bSigma_W$, we obtain $\sigma_0^{-2}=w^{-1}+\mathbf e^{\mathsf T}\bSigma_W^{-1}\mathbf e=w^{-1}+(a_1+a_2-2c_W)/\Delta$ as in~\eqref{eq:optimizer-central}.

For each $i\in[2]$, the marginal distribution of $(X^{(w)},U_i)$ depends on $a_i$ and is independent of the choice of $c_W$. Substituting~\eqref{eq:design-variances} into~\eqref{eq:geo-mmse}, we obtain
{
\begin{align}
\sigma_i^2&=\frac{wa_i}{w+a_i}=\delta_i,\label{eq:side-conditional-variance}\\
a_i&=\frac{w\sigma_i^2}{w-\sigma_i^2}.\label{eq:choice-of-noise}
\end{align}
}
For each $i\in[2]$, let $\theta_i:=we^{-2A_i}$. It follows from~\eqref{eq:geo-exp-ind} that $E_i=\tfrac12\log(w/\sigma_i^2)$ and hence $E_i\le A_i$ if and only if $\sigma_i^2\ge\theta_i$. Since $A_i\ge r_i(w)$, we have $\theta_i\le D_i$. It thus suffices to verify $\theta_i\le \sigma_i^2\le D_i$, $\sigma_0^2\le D_0$ and $E_{12}=F(w)$ in each regime. The bound on $F(w)$ follows from~\eqref{eq:budget-sum-feasible}.

Firstly, suppose that $\Delta_\infty(w)\ge0$. Since $c_W=-w$, we have $\cov(U_1,U_2)=0$. Since the observations are jointly Gaussian, they are independent. Thus, it follows from~\eqref{eq:linear-central-coefficients} that $\sigma_0^2=w-w^2/b_1-w^2/b_2=\sigma_1^2+\sigma_2^2-w$. By the specified choice of $\delta_1$ and $\delta_2$ and~\eqref{eq:side-conditional-variance}, we have
\begin{align}\label{eq:central-effective-side}
\sigma_1^2+\sigma_2^2=w+D_0.
\end{align}
Since $A_i\ge r_i(w)$ and $A_1+A_2\ge r_0(w)$, we have $\theta_i\le D_i<w$ and $\theta_1\theta_2\le wD_0$. Thus,
\begin{align}
\theta_1+\theta_2\le w+\frac{\theta_1\theta_2}{w}\le w+D_0\le D_1+D_2,
\end{align}
where the first inequality follows from $(w-\theta_1)(w-\theta_2)\ge0$ and the last follows from $\Delta_\infty(w)\ge0$. Recall that $\sigma_1^2=\max\{\theta_1,w+D_0-D_2\}$ and $\sigma_2^2=w+D_0-\sigma_1^2$. Since $\theta_1+\theta_2\le w+D_0\le D_1+D_2$ and $\theta_i\le D_i$ for each $i\in[2]$, both terms in the maximum are at most $D_1$ and at most $w+D_0-\theta_2$. Hence,
\begin{align}\label{eq:first-side-range}
\theta_1\le \sigma_1^2\le\min\{D_1,w+D_0-\theta_2\}.
\end{align}
Combining the upper bound on $\sigma_1^2$ with $\sigma_1^2\ge w+D_0-D_2$ yields $\theta_2\le \sigma_2^2\le D_2$. Furthermore, it follows from~\eqref{eq:central-effective-side} that $\sigma_0^2=\sigma_1^2+\sigma_2^2-w=D_0$. Since $U_1$ and $U_2$ are independent, we have $E_{12}=I(X^{(w)};U_1,U_2)=r_0(w)=F(w)$. At the transition $D_1+D_2=w+D_0$, both side distortions equal their respective thresholds.

Secondly, suppose that $\Delta_\infty(w)<0<\Delta_0(w)$. We have $\sigma_i^2=\delta_i=D_i$ and hence $E_i=r_i(w)\le A_i$ for each $i\in[2]$. Recall $t=t^*(w)$ and $\kappa=wt/(w+t)=-c_W$ in~\eqref{eq:coupled-noise-ratio}--\eqref{eq:coupled-noise-positive}. Since $(a_1+\kappa)(a_2+\kappa)-\Delta=\kappa(a_1+a_2+2\kappa)$, it follows from~\eqref{eq:optimizer-central} that
\begin{align}
\frac{1}{\sigma_0^2}&=\frac{1}{w}+\frac{1}{\kappa}\left(\frac{(a_1+\kappa)(a_2+\kappa)}{\Delta}-1\right)\\
&=\frac{1}{w}+\frac{w+t}{wt}\left(\frac{w(D_0+t)}{D_0(w+t)}-1\right)=\frac{1}{D_0},
\end{align}
where the second equality follows from~\eqref{eq:coupled-noise-positive}. Furthermore, it follows from~\eqref{eq:design-variances} that $b_i=w^2/(w-D_i)$ and $b_i/(a_i+\kappa)=(w+t)/(D_i+t)$ for each $i\in[2]$. Substituting into~\eqref{eq:geo-exp-sum} and using~\eqref{eq:coupled-noise-positive} once more, we obtain
\begin{align}
E_{12}&=\frac12\log\left(\frac{(a_1+\kappa)(a_2+\kappa)}{\Delta}\prod_{i\in[2]}\frac{b_i}{a_i+\kappa}\right)\\
&=\frac12\log\frac{w(w+t)(D_0+t)}{D_0(D_1+t)(D_2+t)}=\phi(w,t)=F(w),
\end{align}
where the last equality follows from the choice $t=t^*(w)$ in~\eqref{eq:sum rate}.

Finally, suppose that $\Delta_0(w)\le0$. Independent noises suffice to satisfy the central distortion constraint. Indeed, setting $\sigma_i^2=D_i$ for each $i\in[2]$ and $c_W=0$ yields $\Delta=a_1a_2>0$. Substituting~\eqref{eq:choice-of-noise} into~\eqref{eq:optimizer-central}, we obtain $\sigma_0^{-2}=w^{-1}+a_1^{-1}+a_2^{-1}=D_1^{-1}+D_2^{-1}-w^{-1}$. Hence, $\sigma_0^{-2}-D_0^{-1}=-\Delta_0(w)\ge0$, with equality at the transition. Although the observations share the source $X^{(w)}$ and have covariance $w$, the noise covariance matrix is diagonal. Thus, it follows from~\eqref{eq:geo-exp-sum} that $E_{12}=E_1+E_2=r_1(w)+r_2(w)=F(w)$. Since $E_i=r_i(w)\le A_i$ for each $i\in[2]$, the independent-noise construction establishes~\eqref{eq:channel-feasible} and completes the proof of Lemma~\ref{lem:all-optimizers}.

\emph{Proof of Lemma~\ref{lem:uniform-covariance}.} Recall $\bGamma$ in~\eqref{eq:target-entries} and the noise covariance matrix $\bSigma_W$ in the preceding proof. In each of the three cases, $(a_1,a_2)\in\bbR_+^2$ and $\det\bSigma_W=\Delta>0$. Thus, $\bSigma_W$ is positive definite. Since $X^{(w)}$ is independent of $(W_1,W_2)$ and $U_i=X^{(w)}+W_i$ for each $i\in[2]$, we have
\begin{align}
\bGamma=\bT\begin{pmatrix}w&\bzero_2^{\mathsf T}\\\bzero_2&\bSigma_W\end{pmatrix}\bT^{\mathsf T},\qquad
\bT:=\begin{pmatrix}1&0&0\\1&1&0\\1&0&1\end{pmatrix}.
\end{align}
Since $w>0$ and $\det\bT=1$, $\bGamma$ is positive definite and $\det\bGamma=w\Delta$. Recall from~\eqref{eq:power-interval} and~\eqref{eq:rate-budget-selection} that $w=u(R_1,R_2)-2h_n/\ell$ and $w_-<\min\calK\le u(R_1,R_2)\le\max\calK<w_+$. Since $2h_n/\ell\to0$, we have $w_-\le w\le w_+$ uniformly over $u(R_1,R_2)\in\calK$ for all sufficiently large $n$. By Lemma~\ref{lem:all-optimizers}, $\sigma_i^2\le D_i\le D_{\max}$ for each $i\in[2]$. Thus, it follows from~\eqref{eq:geo-mmse} that
\begin{align}
w_-\le b_i=w+a_i=\frac{w^2}{w-\sigma_i^2}\le\frac{w_+^2}{w_--D_{\max}},\qquad i\in[2].
\end{align}
Consequently, the largest eigenvalue of $\bGamma$ is at most its trace, which is upper bounded by $\Lambda:=w_++2w_+^2/(w_--D_{\max})$. Furthermore, it follows from~\eqref{eq:channel-feasible} that $E_{12}\le A_1+A_2\le R_1+R_2\le 2R_{\max}$. It follows from~\eqref{eq:geo-exp-sum} that
\begin{align}
\det\bGamma=wb_1b_2 e^{-2E_{12}}\ge w_-^3 e^{-4R_{\max}}.
\end{align}
Since the determinant is the product of the three eigenvalues, the smallest eigenvalue is at least $\lambda:=w_-^3 e^{-4R_{\max}}/\Lambda^2$. To obtain the same bounds for any principal submatrix, we apply~\eqref{eq:compactness-spectral-bounds} to vectors whose coordinates outside the corresponding index set are zero. Thus, the largest singular value of the inverse of each such submatrix is at most $1/\lambda$. Applying the bound to $[b_i]$ in~\eqref{eq:linear-coefficients} and to the covariance matrix of $(U_1,U_2)^{\mathsf T}$ in~\eqref{eq:linear-central-coefficients}, we obtain $|\alpha_i|\le w_+/\lambda$ and $\|(\alpha_{01},\alpha_{02})^{\mathsf T}\|\le\sqrt{2}\,w_+/\lambda$, respectively. The desired result in~\eqref{eq:uniform-alpha} follows.

\section{Proof of Lemma~\ref{lem:sharp-probabilities}}\label{app:gram}

Recall the sphere $\calS_m(w)$ in~\eqref{eq:ball-sphere} and fix any $z^m\in\calS_m(w)$. Recall the definitions of $p_i$ and $\pi_i(u_i^m)$ following~\eqref{eq:pair-count}. To evaluate $p_i$, we need the joint density of the power of a Gaussian codeword and its normalized inner product with $z^m$. For $\pi_i(u_i^m)$, we further need the normalized inner product of the other codeword with $u_i^m$. We first derive a common expression for both densities and then integrate over the sets specified by~\eqref{eq:marginal-gram-event-v8} and~\eqref{eq:admissible-event}. To treat both cases, fix $k\in\{1,2\}$, $m>k$ and a real $m\times k$ matrix $\bV$ of rank $k$. Given $\nu\in\bbR_+$, let $Y^m\sim\calN(\bzero_m,\nu \bI_m)$. Define the normalized Gram matrix $\bH:=\bV^{\mathsf T}\bV/m\in\bbR^{k\times k}$, the vector of inner products $\bt:=\bV^{\mathsf T}Y^m/m\in\bbR^k$ and the power $s:=\|Y^m\|^2/m$. Define the Schur complement of $\bH$ in the normalized Gram matrix of $[\bV,Y^m]$ as
\begin{align}\label{eq:merged-projection-entries}
s_{\mathrm{res}}:=s-\bt^{\mathsf T}\bH^{-1}\bt.
\end{align}
Let $\bP_{\bV}:=\bV(\bV^{\mathsf T}\bV)^{-1}\bV^{\mathsf T}$ denote the orthogonal projection onto the column space of $\bV$. Since $\bV^{\mathsf T}\bP_{\bV}=\bV^{\mathsf T}$, the vector $\bt$ depends only on $\bP_{\bV}Y^m$. Furthermore, $m s_{\mathrm{res}}=\|(\bI_m-\bP_{\bV})Y^m\|^2$. The two Gaussian projections are independent since their cross-covariance matrix is zero. Consequently, $\bt\sim\calN(\bzero_k,\nu \bH/m)$ is independent of $s_{\mathrm{res}}$. Since $\bI_m-\bP_{\bV}$ is an orthogonal projection of rank $m-k$, there exists an orthogonal matrix $\bQ$ such that
\begin{align}
\bQ^{\mathsf T}(\bI_m-\bP_{\bV})\bQ
=\begin{pmatrix}\bI_{m-k}&\bzero\\\bzero&\bzero_{k\times k}\end{pmatrix}.
\end{align}
By rotational invariance, the entries of $\bQ^{\mathsf T}Y^m/\sqrt{\nu}$ are independent standard Gaussian random variables. Thus, $m s_{\mathrm{res}}/\nu$, the sum of the squares of the first $m-k$ entries, has the $\chi^2_{m-k}$ distribution.

The change of variable from $m s_{\mathrm{res}}/\nu$ to $s_{\mathrm{res}}$ introduces a factor of $m/\nu$ in the density. For fixed $\bt$, the change from $s_{\mathrm{res}}$ to $s$ has unit Jacobian. Multiplying the two densities and using~\eqref{eq:merged-projection-entries}, we obtain the joint density of $(\bt,s)$ for $s_{\mathrm{res}}>0$ as
\begin{align}
f_{k,\nu,\bH}(\bt,s)=
\frac{(m/(2\pi\nu))^{k/2}}{\sqrt{\det \bH}}\,
\frac{(m/(2\nu))^{(m-k)/2}}{\Gamma((m-k)/2)}\,
s_{\mathrm{res}}^{(m-k)/2-1}e^{-ms/(2\nu)}.
\end{align}
Given $s_{\mathrm{res}}>0$, define $J_{\nu,\bH}(\bt,s):=\tfrac12(s/\nu-1-\log(s_{\mathrm{res}}/\nu))$. To separate the exponential term from the polynomial factor, define
\begin{align}\label{eq:gram-coefficient}
C_{m,k}:=\left(\frac{m}{2\pi}\right)^{k/2}
\frac{(m/2)^{(m-k)/2}e^{-m/2}}{\Gamma((m-k)/2)}.
\end{align}
It follows from Stirling's formula~\cite[Eq.~(5.11.1)]{dlmf16} that the second factor in~\eqref{eq:gram-coefficient} is asymptotic to $\sqrt{(m-k)/(4\pi)}\,(1+k/(m-k))^{(m-k)/2}e^{-k/2}$. Since $k\in\{1,2\}$, the second factor is of order $\sqrt m$ and hence $C_{m,k}\asymp m^{(k+1)/2}$. Rewriting the density, we have
\begin{align}\label{eq:merged-projection-normalized}
f_{k,\nu,\bH}(\bt,s)=\frac{C_{m,k}\exp\{-mJ_{\nu,\bH}(\bt,s)\}}{\sqrt{\det \bH}\,s_{\mathrm{res}}^{1+k/2}}.
\end{align}

We next show that the density in~\eqref{eq:merged-projection-normalized} is within constant factors of its value at the prescribed inner products, uniformly over the codewords under consideration. For each $i\in[2]$, we use $\bV=[z^m]$ when drawing the codeword on link $i$ and $\bV=[z^m,u_i^m]$ when drawing the other codeword for a fixed $u_i^m\in\calH_i(z^m)$. In either case, define
\begin{align}
\bG:=\frac1m[\bV,Y^m]^{\mathsf T}[\bV,Y^m]=\begin{pmatrix}\bH&\bt\\ \bt^{\mathsf T}&s\end{pmatrix}.
\end{align}
Let $\bG^\circ$ denote the corresponding principal submatrix of $\bGamma$ in~\eqref{eq:target-entries}, with its rows and columns ordered as in $[\bV,Y^m]$. Denote the quantities evaluated at $\bG^\circ$ by $\bH^\circ,\bt^\circ,s^\circ,s_{\mathrm{res}}^\circ$ and define $J^\circ:=J_{\nu,\bH^\circ}(\bt^\circ,s^\circ)$.

We first verify that the density formula applies throughout the closed integration box, including its boundary. For $k=1$, we have $\bH=[w]$. For $k=2$, fix any $u_i^m\in\calH_i(z^m)$. It follows from~\eqref{eq:marginal-gram-event-v8} that each entry of $\bH-\bH^\circ$ has absolute value at most $1/m$. Thus, $\sigma_{\max}(\bH-\bH^\circ)\le 2/m$ and~\eqref{eq:compactness-spectral-bounds} ensures that $[z^m,u_i^m]$ has full column rank for all sufficiently large $m$, uniformly in $u_i^m$. For either value of $k$, take any $(\bt,s)$ in the closed box specified by the remaining constraints in~\eqref{eq:marginal-gram-event-v8} and~\eqref{eq:admissible-event} and form the block matrix $\bG$ with these entries. Each entry of $\bG-\bG^\circ$ has absolute value at most $1/m$. Hence, $\sigma_{\max}(\bG-\bG^\circ)\le(k+1)/m\le3/m$. It follows from~\eqref{eq:compactness-spectral-bounds} that every matrix on the line segment joining $\bG^\circ$ and $\bG$ has eigenvalues in $[\lambda/2,2\Lambda]$ for all sufficiently large $m$, uniformly over the entire box. In particular, the same eigenvalue bounds hold for the principal submatrix $\bH$. To bound the Schur complement, we complete the square and obtain
\begin{align}
s_{\mathrm{res}}=\min_{\by\in\bbR^k}(\by^{\mathsf T},1)\bG(\by^{\mathsf T},1)^{\mathsf T}\ge\frac{\lambda}{2}.
\end{align}
Choosing $\by=\bzero_k$ yields $s_{\mathrm{res}}\le s\le2\Lambda$. Thus, the entire integration domain lies in the support of the density. Furthermore, $\nu$ is either $b_1$ or $b_2$ and hence belongs to $[\lambda,\Lambda]$. On the compact set defined by $(\lambda/2)\bI_{k+1}\preceq\bG\preceq 2\Lambda\bI_{k+1}$ and $\nu\in[\lambda,\Lambda]$, the first derivatives of $J_{\nu,\bH}(\bt,s)$ with respect to the entries of $\bG$ are bounded. Since each entry of $\bG-\bG^\circ$ has absolute value at most $1/m$, the mean value theorem yields $|J_{\nu,\bH}(\bt,s)-J^\circ|\le C/m$ for a constant $C$ independent of $m$, $z^m$, the admissible codeword and the point in the integration box. Hence,
\begin{align}
e^{-C}\le\frac{\exp\{-mJ_{\nu,\bH}(\bt,s)\}}{\exp\{-mJ^\circ\}}\le e^C.
\end{align}
The eigenvalue bounds on $\bH$ and the bounds on $s_{\mathrm{res}}$ also bound $\sqrt{\det\bH}\,s_{\mathrm{res}}^{1+k/2}$ above and away from zero uniformly. Thus, it follows from~\eqref{eq:gram-coefficient} and~\eqref{eq:merged-projection-normalized} that
\begin{align}\label{eq:density-uniform}
f_{k,\nu,\bH}(\bt,s)\asymp m^{(k+1)/2}e^{-mJ^\circ}.
\end{align}

The integration box has $k+1$ coordinates, each ranging over an interval of length $2/m$. Since~\eqref{eq:density-uniform} holds throughout the box with the same two constants, the probability is bounded above and below by constant multiples of
\begin{align}
\left(\frac2m\right)^{k+1}m^{(k+1)/2}e^{-mJ^\circ}
=2^{k+1}m^{-(k+1)/2}e^{-mJ^\circ}.
\end{align}
For $k=1$, let $\bV=[z^m]$ and $\nu=b_i$. Then $\bH^\circ=[w]$, $\bt^\circ=(w)$ and $s^\circ=b_i$. Thus, $s_{\mathrm{res}}^\circ=b_i-w=a_i$ and $J^\circ=\tfrac12\log(b_i/a_i)=E_i$. Applying the preceding estimate to the rectangle in~\eqref{eq:marginal-gram-event-v8} yields $p_i\asymp m^{-1}e^{-mE_i}$. To evaluate the conditional probability for $k=2$, fix any $u_i^m\in\calH_i(z^m)$, let $j=3-i$ and set $\bV=[z^m,u_i^m]$ and $\nu=b_j$. Since $\det \bH^\circ=wa_i$ and $\det\bGamma=w\Delta$, the Schur determinant identity yields $s_{\mathrm{res}}^\circ=\det\bGamma/\det \bH^\circ=\Delta/a_i$. Recalling that $s^\circ=b_j$, we have
\begin{align}
J^\circ=\frac12\log\frac{b_ja_i}{\Delta}
=\frac12\log\frac{b_ib_j}{\Delta}-\frac12\log\frac{b_i}{a_i}=E_{12}-E_i.
\end{align}
For $k=2$, the three remaining constraints in~\eqref{eq:admissible-event} therefore yield~\eqref{eq:sharp-completion-prob} uniformly over $u_i^m\in\calH_i(z^m)$, including the boundary. Finally, let $P_{U_{i,r}^m(k_i)}$ denote the distribution of the codeword on link $i$ in~\eqref{eq:codeword-gen}. Since $\pi_i(u_i^m)=0$ outside $\calH_i(z^m)$, conditioning on the codeword on link $i$ yields
\begin{align}
p_{12}&=\int_{\calH_i(z^m)}\pi_i(u_i^m)\,\mathrm dP_{U_{i,r}^m(k_i)}(u_i^m)\\
&\asymp p_i\,m^{-3/2}e^{-m(E_{12}-E_i)}\\
&\asymp m^{-5/2}e^{-mE_{12}},
\end{align}
where the first estimate follows from~\eqref{eq:sharp-completion-prob}. In particular, the constants in the upper and lower bounds on $\pi_i(u_i^m)$ are independent of $u_i^m\in\calH_i(z^m)$ and hence can be taken outside the integral. The remaining integral is $p_i$. Substituting~\eqref{eq:sharp-side-prob} establishes~\eqref{eq:sharp-pair-prob} and completes the proof of Lemma~\ref{lem:sharp-probabilities}.

\section{Calculations for the Numerical Examples}\label{app:examples}

We first derive the sum rate dispersion in Fig.~\ref{fig:dispersion-regimes} and the rate constraints used in Fig.~\ref{fig:region-convergence}. Recall that $z_\varepsilon=\rmQ^{-1}(\varepsilon)$. We fix $S=1$ and $D_1=D_2=3/5$ and let $D_0$ vary over $(0,3/5)$. Combining the two equal side terms in~\eqref{eq:phi-shape-derivative}, we obtain
\begin{align}
2\partial_t\phi(1,t)
=\frac1{1+t}+\frac1{D_0+t}-\frac2{3/5+t}
=\frac{3-7D_0+(1-5D_0)t}{5(1+t)(D_0+t)(3/5+t)}.
\end{align}
Since the denominator is positive for $t\in\bbR_{+,0}$, the sign of the numerator implies that
\begin{align}
t^*(1)=
\begin{cases}
\infty,&\text{if }0<D_0\le1/5,\\
(3-7D_0)/(5D_0-1),&\text{if }1/5<D_0<3/7,\\
0,&\text{if }3/7\le D_0<3/5.
\end{cases}
\end{align}
For $1/5<D_0<3/7$, we have $1/(1+t^*(1))=(5D_0-1)/(2(1-D_0))$. Thus, it follows from~\eqref{eq:dispersion} that $V_\Sigma=\tfrac12(1+1/(1+t^*(1)))^2=(1+3D_0)^2/[8(1-D_0)^2]$. At $D_0=1/5$ and $D_0=3/7$, the expression equals $1/2$ and $2$, respectively, in agreement with the two adjacent regimes in Fig.~\ref{fig:dispersion-regimes}.

For $D_0=3/10$, we have $t^*(1)=9/5$, $V_\Sigma=361/392$ and $\beta_\Sigma=19/(14\sqrt2)$. Furthermore, $r_1(1)=r_2(1)=\tfrac12\log(5/3)$ and
\begin{align}
F(1)=\phi(1,9/5)=\frac12\log\frac{(1+9/5)(3/10+9/5)}{(3/10)(3/5+9/5)^2}
=\frac12\log\frac{245}{72}.
\end{align}
Since $245/72>(5/3)^2$, the symmetric point $(F(1)/2,F(1)/2)$ lies in the interior of the segment $AB$. It follows from case~(iii) of~\eqref{eq:five-cases} that the only constraint at the symmetric rate pair is
\begin{align}\label{eq:example-face-offset}
L_1+L_2\ge\beta_\Sigma z_\varepsilon=\frac{19z_\varepsilon}{14\sqrt2}.
\end{align}
At $A=(\tfrac12\log(5/3),\tfrac12\log(49/24))$, the additional constraint in case~(ii) is $L_1\ge z_\varepsilon/\sqrt2$. It follows from~\eqref{eq:example-face-offset} that if $L_1=z_\varepsilon/\sqrt2$, the minimum $L_2$ is $5z_\varepsilon/(14\sqrt2)$.

We next examine how the allowable joint excess-distortion probability affects the minimum common second-order rate at $A$. Keep the distortion levels fixed and set $L_1=L_2=L$. The rate constraint for side decoder~1 requires $L\ge z_\varepsilon/\sqrt2$, while~\eqref{eq:example-face-offset} requires $2L\ge19z_\varepsilon/(14\sqrt2)$. Consequently, by case~(ii) of~\eqref{eq:five-cases}, we have
\begin{align}
L_{\min}=\max\left\{\frac{z_\varepsilon}{\sqrt2},\frac{19z_\varepsilon}{28\sqrt2}\right\}.
\end{align}
Since $1/\sqrt2>19/(28\sqrt2)$, the individual rate constraint determines $L_{\min}$ when $z_\varepsilon>0$, i.e., $\varepsilon<1/2$. For $\varepsilon>1/2$, multiplying by $z_\varepsilon<0$ reverses the inequality and the sum rate constraint determines $L_{\min}$. At $\varepsilon=1/2$, both constraints hold with equality at $L=0$.

For the asymmetric example in Fig.~\ref{fig:corner-region}(a), let $S=1$, $D_0=1/11$, $D_1=1/2$ and $D_2=1/3$. It follows from~\eqref{eq:phi-shape-derivative} that
\begin{align}
2\partial_t\phi(1,t)=\frac{(1-t)(17t+7)}{66(1+t)(1/11+t)(1/2+t)(1/3+t)}.
\end{align}
Thus, $t^*(1)=1$, $F(1)=\phi(1,1)=\tfrac12\log12$ and $V_\Sigma=9/8$. At $A=(\tfrac12\log2,\tfrac12\log6)$, the second individual rate exceeds $r_2(1)$ by $\tfrac12\log2$. Hence, only the first individual rate constraint and the sum rate constraint are active. It follows from case~(ii) of~\eqref{eq:five-cases} and $\beta_\Sigma=\sqrt{V_\Sigma}=3/(2\sqrt2)$ that the second-order rate pairs satisfy
\begin{align}\label{eq:corner-example-projection}
L_1\ge z_\varepsilon/\sqrt2,\qquad L_1+L_2\ge\frac{3z_\varepsilon}{2\sqrt2}.
\end{align}
For $\varepsilon=0.1$, substituting $L_1=z_\varepsilon/\sqrt2$ and $L_1=\sqrt2\,z_\varepsilon$ into~\eqref{eq:corner-example-projection}, we obtain the minimum values $z_\varepsilon/(2\sqrt2)\simeq0.4531$ and $-z_\varepsilon/(2\sqrt2)\simeq-0.4531$, respectively, as illustrated in Fig.~\ref{fig:corner-region}(a). For Fig.~\ref{fig:corner-region}(b), we retain $D_1=1/2$ and $D_2=1/3$ and set $D_0=3/10$. It follows from~\eqref{eq:branch-zero} that $\Delta_0(1)=10/3+1-2-3=-2/3$. Thus, $F(1)=r_1(1)+r_2(1)$ and it follows from~\eqref{eq:collapsed-corner} that both choices of $L_1$ yield the same minimum $L_2=z_\varepsilon/\sqrt2\simeq0.9062$.

The three regimes in Fig.~\ref{fig:dispersion-regimes} also arise if we vary the source variance while keeping all three distortion levels fixed. For example, let $D_0=1/2$ and $D_1=D_2=3/5$, so that $S>3/5$. It follows from~\eqref{eq:branch-conditions} and~\eqref{eq:branch-zero} that $\Delta_\infty(S)=7/10-S$ and $\Delta_0(S)=1/S-4/3$. For $3/5<S\le7/10$, the first expression is nonnegative and hence $F(S)=r_0(S)$. For $7/10<S<3/4$, the two expressions have opposite signs and the maximum in~\eqref{eq:sum rate} occurs at a finite positive $t^*(S)$. Finally, for $S\ge3/4$, the second expression is nonpositive and $F(S)=r_1(S)+r_2(S)$. Thus, increasing $S$ moves the sum rate dispersion from $1/2$ to $2$ through the strictly coupled regime in~\eqref{eq:dispersion}.

\bibliographystyle{IEEEtran}
\bibliography{references}

\begin{thebibliography}{10}
\providecommand{\url}[1]{#1}
\csname url@samestyle\endcsname
\providecommand{\newblock}{\relax}
\providecommand{\bibinfo}[2]{#2}
\providecommand{\BIBentrySTDinterwordspacing}{\spaceskip=0pt\relax}
\providecommand{\BIBentryALTinterwordstretchfactor}{4}
\providecommand{\BIBentryALTinterwordspacing}{\spaceskip=\fontdimen2\font plus
\BIBentryALTinterwordstretchfactor\fontdimen3\font minus
  \fontdimen4\font\relax}
\providecommand{\BIBforeignlanguage}[2]{{%
\expandafter\ifx\csname l@#1\endcsname\relax
\typeout{** WARNING: IEEEtran.bst: No hyphenation pattern has been}%
\typeout{** loaded for the language `#1'. Using the pattern for}%
\typeout{** the default language instead.}%
\else
\language=\csname l@#1\endcsname
\fi
#2}}
\providecommand{\BIBdecl}{\relax}
\BIBdecl

\bibitem{shannon1959fidelity}
C.~E. Shannon, ``Coding theorems for a discrete source with a fidelity
  criterion,'' in \emph{IRE National Convention Record}, vol.~7, 1959, pp.
  142--163.

\bibitem{zhoumotani2023monograph}
L.~Zhou and M.~Motani, ``Finite blocklength lossy source coding for discrete
  memoryless sources,'' \emph{Foundations and Trends in Communications and
  Information Theory}, vol.~20, no.~3, pp. 157--389, June 2023, author version,
  \href{https://arxiv.org/abs/2301.07871}{arXiv:2301.07871}.

\bibitem{ingberkochman2011}
A.~Ingber and Y.~Kochman, ``The dispersion of lossy source coding,'' in
  \emph{Data Compression Conference}, 2011, pp. 53--62.

\bibitem{kostinaverdu2012}
V.~Kostina and S.~Verd{\'u}, ``Fixed-length lossy compression in the finite
  blocklength regime,'' \emph{IEEE Transactions on Information Theory},
  vol.~58, no.~6, pp. 3309--3338, Jun. 2012.

\bibitem{equitzcover1991}
W.~H.~R. Equitz and T.~M. Cover, ``Successive refinement of information,''
  \emph{IEEE Transactions on Information Theory}, vol.~37, no.~2, pp. 269--275,
  1991.

\bibitem{rimoldi1994sr}
B.~Rimoldi, ``Successive refinement of information: Characterization of the
  achievable rates,'' \emph{IEEE Transactions on Information Theory}, vol.~40,
  no.~1, pp. 253--259, Jan. 1994.

\bibitem{zhoutanmotani2017sr}
L.~Zhou, V.~Y.~F. Tan, and M.~Motani, ``Second-order and moderate deviations
  asymptotics for successive refinement,'' \emph{IEEE Transactions on
  Information Theory}, vol.~63, no.~5, pp. 2896--2921, May 2017.

\bibitem{noingberweissman2016sr}
A.~No, A.~Ingber, and T.~Weissman, ``Strong successive refinability and
  rate-distortion-complexity tradeoff,'' \emph{IEEE Transactions on Information
  Theory}, vol.~62, no.~6, pp. 3618--3635, June 2016.

\bibitem{graywyner1974}
R.~M. Gray and A.~D. Wyner, ``Source coding for a simple network,'' \emph{Bell
  System Technical Journal}, vol.~53, no.~9, pp. 1681--1721, Nov. 1974.

\bibitem{watanabe2017gw}
S.~Watanabe, ``Second-order region for {Gray--Wyner} network,'' \emph{IEEE
  Transactions on Information Theory}, vol.~63, no.~2, pp. 1006--1018, Feb.
  2017.

\bibitem{zhoutanmotani2017gw}
L.~Zhou, V.~Y.~F. Tan, and M.~Motani, ``Discrete lossy {Gray--Wyner} revisited:
  Second-order asymptotics, large and moderate deviations,'' \emph{IEEE
  Transactions on Information Theory}, vol.~63, no.~3, pp. 1766--1791, Mar.
  2017.

\bibitem{zhouyu2026gw}
L.~Zhou and L.~Yu, ``Exact second-order asymptotics for the {G}aussian
  {Gray--Wyner} problem,'' arXiv:2610.38306, Oct. 2026.

\bibitem{elgamalcover1982}
A.~A. El~Gamal and T.~M. Cover, ``Achievable rates for multiple descriptions,''
  \emph{IEEE Transactions on Information Theory}, vol.~28, no.~6, pp. 851--857,
  Nov. 1982.

\bibitem{goyal2001}
V.~K. Goyal, ``Multiple description coding: Compression meets the network,''
  \emph{IEEE Signal Processing Magazine}, vol.~18, no.~5, pp. 74--93, 2001.

\bibitem{zhangberger1987}
Z.~Zhang and T.~Berger, ``New results in binary multiple descriptions,''
  \emph{IEEE Transactions on Information Theory}, vol.~33, no.~4, pp. 502--521,
  1987.

\bibitem{kochmanordentlichpolyanskiy2018}
Y.~Kochman, O.~Ordentlich, and Y.~Polyanskiy, ``{Ozarow}-type outer bounds for
  memoryless sources and channels,'' in \emph{Proceedings of the IEEE
  International Symposium on Information Theory (ISIT)}, 2018, pp. 1774--1778.

\bibitem{ozarow1980}
L.~Ozarow, ``On a source-coding problem with two channels and three
  receivers,'' \emph{Bell System Technical Journal}, vol.~59, no.~10, pp.
  1909--1921, Dec. 1980.

\bibitem{ahlswede1985md}
R.~Ahlswede, ``The rate-distortion region for multiple descriptions without
  excess rate,'' \emph{IEEE Transactions on Information Theory}, vol.~31,
  no.~6, pp. 721--726, Nov. 1985.

\bibitem{fuyeung2002md}
F.-W. Fu and R.~W. Yeung, ``On the rate-distortion region for multiple
  descriptions,'' \emph{IEEE Transactions on Information Theory}, vol.~48,
  no.~7, pp. 2012--2021, July 2002.

\bibitem{brolinchenliu2026md}
C.~Brolin, J.~Chen, and Y.~Liu, ``On the tightness of the {Zhang--Berger}
  region for two-description coding,''
  \href{https://arxiv.org/abs/2612.16425}{arXiv:2612.16425}, Dec. 2026.

\bibitem{zamir1999}
R.~Zamir, ``Gaussian codes and {Shannon} bounds for multiple descriptions,''
  \emph{IEEE Transactions on Information Theory}, vol.~45, no.~7, pp.
  2629--2636, Nov. 1999.

\bibitem{yassaeearefgohari2013oneshot}
M.~H. Yassaee, M.~R. Aref, and A.~Gohari, ``A technique for deriving one-shot
  achievability results in network information theory,'' arXiv:1303.0696, 2013.

\bibitem{liuyassaeeVerdu2019covering}
J.~Liu, M.~H. Yassaee, and S.~Verd{\'u}, ``Sharp bounds for mutual covering,''
  \emph{IEEE Transactions on Information Theory}, vol.~65, no.~12, pp.
  8067--8083, Dec. 2019.

\bibitem{zhoumotani2019fy}
L.~Zhou and M.~Motani, ``Non-asymptotic converse bounds and refined asymptotics
  for two source coding problems,'' \emph{IEEE Transactions on Information
  Theory}, vol.~65, no.~10, pp. 6414--6440, Oct. 2019.

\bibitem{zhoutanmotani2019gaussiancodebooks}
L.~Zhou, V.~Y.~F. Tan, and M.~Motani, ``Refined asymptotics for rate-distortion
  using {G}aussian codebooks for arbitrary sources,'' \emph{IEEE Transactions
  on Information Theory}, vol.~65, no.~5, pp. 3145--3159, May 2019.

\bibitem{baiwuzhou2023gaussiansr}
L.~Bai, Z.~Wu, and L.~Zhou, ``Achievable refined asymptotics for successive
  refinement using {G}aussian codebooks,'' \emph{IEEE Transactions on
  Information Theory}, vol.~69, no.~6, pp. 3525--3543, Jun. 2023.

\bibitem{zhou2026discretewz}
L.~Zhou, ``Exact second-order asymptotics for the discrete {Wyner--Ziv}
  problem,'' \href{https://arxiv.org/abs/2610.11998}{arXiv:2610.11998}, Oct.
  2026.

\bibitem{berry1941accuracy}
A.~C. Berry, ``The accuracy of the {Gaussian} approximation to the sum of
  independent variates,'' \emph{Transactions of the American Mathematical
  Society}, vol.~49, no.~1, pp. 122--136, 1941.

\bibitem{esseen1942liapounoff}
C.-G. Esseen, ``On the {Liapounoff} limit of error in the theory of
  probability,'' \emph{Arkiv f{\"o}r Matematik, Astronomi och Fysik}, vol. 28A,
  no.~9, pp. 1--19, 1942.

\bibitem{dumer2007covering}
I.~Dumer, ``Covering spheres with spheres,'' \emph{Discrete \& Computational
  Geometry}, vol.~38, pp. 665--679, 2007.

\bibitem{vershynin2018}
R.~Vershynin, \emph{High-Dimensional Probability: An Introduction with
  Applications in Data Science}.\hskip 1em plus 0.5em minus 0.4em\relax
  Cambridge, U.K.: Cambridge University Press, 2018.

\bibitem{coverthomas2006}
T.~M. Cover and J.~A. Thomas, \emph{Elements of Information Theory},
  2nd~ed.\hskip 1em plus 0.5em minus 0.4em\relax Hoboken, NJ, USA:
  Wiley-Interscience, 2006.

\bibitem{dlmf16}
{National Institute of Standards and Technology}, ``{NIST} digital library of
  mathematical functions, {\S}5.11, {Asymptotic expansions},'' 2026.

\bibitem{tan2026thirdlossy}
V.~Y.~F. Tan, ``Third-order asymptotics for fixed-length lossy compression of
  discrete memoryless sources,'' arXiv:2611.13573, 2026.

\bibitem{viaud2026channel}
T.~Viaud and I.~Kontoyiannis, ``The sample complexity of channel coding,''
  arXiv:2611.21395, 2026.

\bibitem{viaud2026lossless}
------, ``The sample complexity of lossless data compression,'' \emph{IEEE
  Transactions on Information Theory}, vol.~72, no.~11, pp. 8177--8194, Nov.
  2026.

\end{thebibliography}
\end{document}